%% file: main.tex
\documentclass[acmsmall,nonacm,screen]{acmart}
\acmJournal{TOSEM}
\definecolor{TOSEMCitationBlue}{HTML}{005697}
\AtEndPreamble{\hypersetup{allcolors=black, citecolor=TOSEMCitationBlue}}

\usepackage{array,tabularx,booktabs,ragged2e,calc}
\usepackage{colortbl,threeparttable,placeins}
\usepackage{tcolorbox}
\newtcolorbox{findingbox}{
  colback=black!5, colframe=black!25, boxrule=0.5pt, arc=2pt,
  boxsep=0pt, left=6pt, right=6pt, top=4pt, bottom=4pt,
  before skip=6pt plus 1pt minus 1pt, after skip=6pt plus 1pt minus 1pt
}
\newcommand{\rqanswer}[1]{\underline{\textbf{Answer to RQ#1:}}}
\newcolumntype{L}[1]{>{\RaggedRight\arraybackslash}p{#1}}
\newcolumntype{Y}{>{\RaggedRight\arraybackslash}X}
\newcommand{\ReplicationLink}{\url{https://github.com/Lv-gt/Responses-to-Newcomers}}

\begin{document}
\raggedbottom
\input{front-matter}
\maketitle
\hypersetup{pdfkeywords={open source software, pull requests, newcomers, generative AI, coding agents, code review}}
\clearpage
\input{sections/01-introduction}
\input{sections/02-related-work}
\input{sections/03-study-design}
\input{sections/04-rq1-reach}
\input{sections/05-rq2-content}
\input{sections/06-rq3-follow-up}
\input{sections/07-discussion}
\input{sections/08-threats-to-validity}
\input{sections/09-conclusion}
\input{sections/10-data-availability}
\input{sections/11-ethics}

\FloatBarrier
\input{sections/appendices}
\bibliographystyle{FirstCitation}
\begingroup
\interlinepenalty=10000
\def\UrlBigBreaks{}
\appto\UrlOrds{\do\:}
\def\UrlBreaks{\do\/\do\-}
\def\showURL#1{\rightskip=0pt plus 3em\relax #1}
\emergencystretch=1em
\bibliography{references}
\endgroup
\end{document}

%% file: front-matter.tex
\title[Human and GenAI Responses to Newcomers]{Human and GenAI Responses to Newcomers: From First Pull Requests to Subsequent Contributions}

\author{Xiaobo Lv}
\email{lvxb@smail.nju.edu.cn}
\author{Jierui Zhang}
\email{jieruizhang@smail.nju.edu.cn}
\author{Liang Wang}
\authornotemark[1]
\email{wl@nju.edu.cn}
\author{Xianping Tao}
\email{txp@nju.edu.cn}
\affiliation{%
  \institution{State Key Laboratory for Novel Software Technology, Nanjing University, Nanjing}
  \city{Nanjing}
  \country{China}
}
\authorsaddresses{Authors' Contact Information: Xiaobo Lv, State Key Laboratory for Novel Software Technology, Nanjing University, Nanjing, China; e-mail: \href{mailto:lvxb@smail.nju.edu.cn}{lvxb@smail.nju.edu.cn};
Jierui Zhang, State Key Laboratory for Novel Software Technology, Nanjing University, Nanjing, China; e-mail: \href{mailto:jieruizhang@smail.nju.edu.cn}{jieruizhang@smail.nju.edu.cn};
Liang Wang (corresponding author), State Key Laboratory for Novel Software Technology, Nanjing University, Nanjing, China; e-mail: \href{mailto:wl@nju.edu.cn}{wl@nju.edu.cn};
Xianping Tao, State Key Laboratory for Novel Software Technology, Nanjing University, Nanjing, China; e-mail: \href{mailto:txp@nju.edu.cn}{txp@nju.edu.cn}.\newline
\textsuperscript{*}For correspondence, please contact Liang Wang.}
\renewcommand{\shortauthors}{Xiaobo Lv et~al.}

\begin{abstract}
\par\addvspace{5pt}
\hrule height 0.4pt\relax
\addvspace{3pt}
Open source projects depend on a steady influx of newcomers, and the response to a newcomer's first pull request (PR) has long been linked to their subsequent contributions. Today, generative AI (GenAI) review tools are increasingly providing such responses. Yet it remains unclear whether GenAI responses can support newcomers as human responses do. To examine this, we analyzed the first PRs of 266,584 newcomers in 718 GitHub repositories, comparing the baseline period (January 2023--July 2024) with the focal period (January 2025--July 2026), when coding agents and GenAI review tools spread rapidly. We classified 1,018,907 responses posted by identifiable accounts within 31~days of PR creation by responder type and coded the support they provided. For newcomers whose first PR fell in the focal period, we linked subsequent PRs opened in the same repository over the next 12~weeks to the responses they had received beforehand. Our results show that, for response reach, the share of newcomers who received any response remained stable (88.0\% vs.~87.4\%), but the share who received a human response fell from 74.8\% to 64.3\% as newcomer growth outpaced the growth in human responders. Meanwhile, the share who received a GenAI response rose from 0.9\% to 19.9\%. Regarding response content, GenAI reviewers provided technical support to a larger share of the newcomers they answered than humans did (69.8\% vs.~58.5\%), but seldom provided social support (5.6\%). Regarding subsequent contributions, human responses were associated with more subsequent PRs (incidence rate ratio 1.90). When no human had responded, we found no such association for GenAI responses. Human technical support was also associated with more subsequent PRs, whereas GenAI technical support was not. Even after accounting for whether the first PR was open, merged, or closed, this contrast held both when comparing different newcomers and when comparing the same newcomer before and after receiving such support. For newcomers whose first PR was assisted by a coding agent, human responses and human technical support were also associated with more subsequent PRs. These findings reveal a responsiveness illusion: stable aggregate response rates can mask a decline in the reach of human responses, which are associated with more subsequent contributions. Projects and platforms should therefore distinguish human from automated responses and use this distinction to guide the allocation of limited maintainer attention.
\end{abstract}

\ccsdesc[500]{Software and its engineering~Open source model}
\ccsdesc[500]{Software and its engineering~Collaboration in software development}
\ccsdesc[500]{Human-centered computing~Empirical studies in collaborative and social computing}
\keywords{open source software, pull requests, newcomers, generative AI,\texorpdfstring{\newline}{ }coding agents, code review}

%% file: sections/01-introduction.tex
\section{Introduction}\label{sec:1}

Retaining new contributors is a long-standing challenge for open source software (OSS) projects, where one-time contributors remain common~\citep{pinto2016more,steinmacher2018almost,chen2025communities}. For a developer who opens a first pull request (PR) to a project, the response to that PR partially signals how the project treats outside contributors. In pull-based development, code review not only functions as a quality gate but also shows how a project allocates its attention, passes on knowledge, and decides whether to accept outside contributions~\citep{bacchelli2013expectations,gousios2014exploratory,yang2026roadmap}. Research on online communities and OSS has linked the responses to a first contribution to later participation. Newcomers who receive a reply are more likely to participate again~\citep{joyce2006predicting}. Missing or delayed responses, and responses that lack the guidance and friendly support newcomers need, are among the main barriers newcomers report~\citep{steinmacher2015systematic,steinmacher2015social}. PR acceptance has also been linked to future contributions~\citep{legay2018impact}.

\begin{figure}[!htbp]
  \centering
  \includegraphics[width=\linewidth]{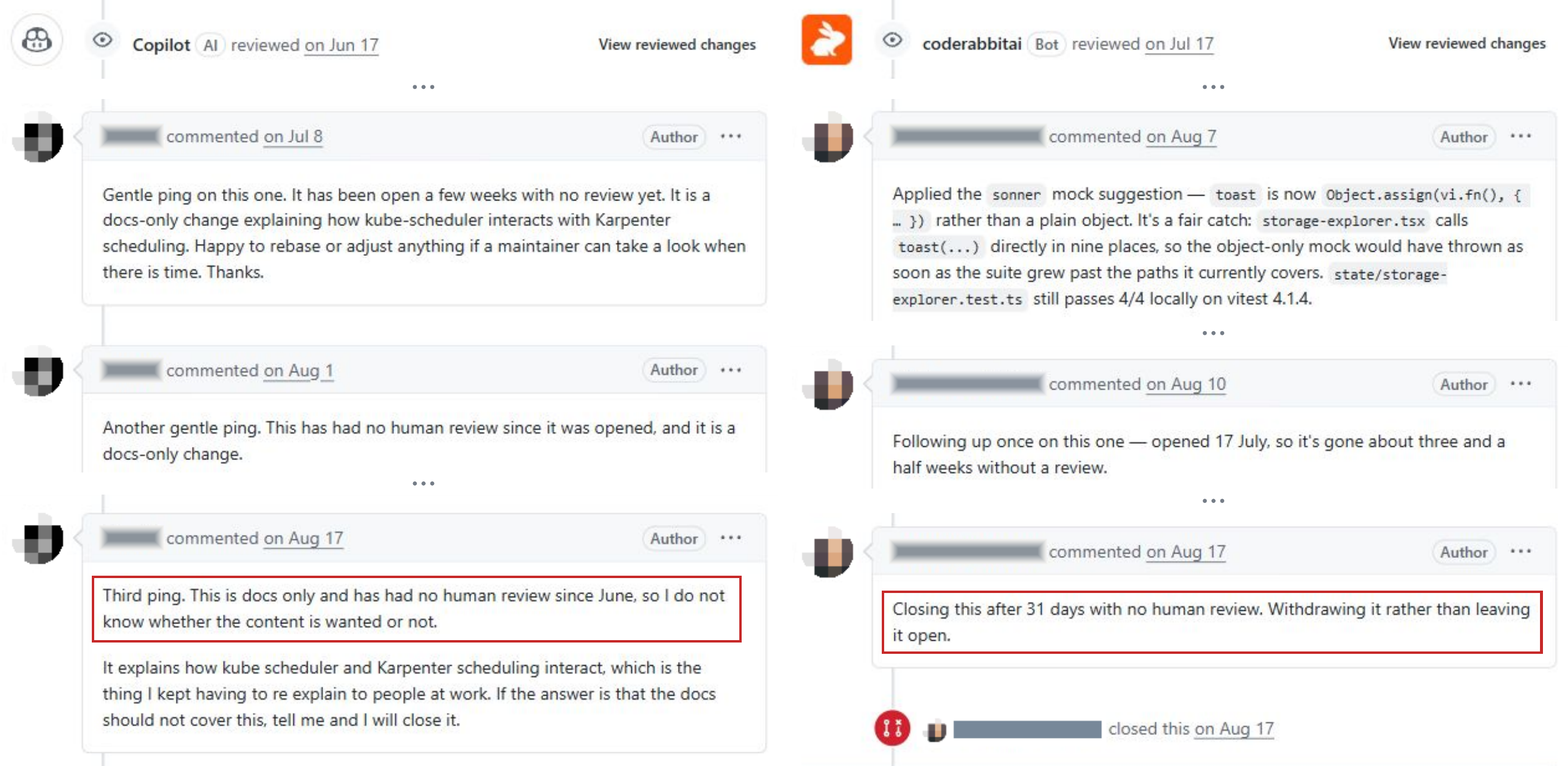}
  \caption{Newcomers seeking human review after receiving GenAI responses to their first PRs.}
  \Description{Two GitHub timelines with author names obscured. After a Copilot review, a newcomer asked three times for human review and expressed uncertainty about whether the project wanted the change. After a CodeRabbit review, another reported applying a suggestion, sought human review, and closed the PR after 31 days.}
  \label{fig:intro-cases}
\end{figure}

Generative AI (GenAI) is now extending from programming assistance to workflow automation, and it is changing both the contribution and review sides of pull-based development. On the contribution side, coding agents have spread rapidly since 2025~\citep{robbes2026agentic}. Unlike earlier large language models (LLMs), which were used mainly for chat and code completion, coding agents can carry out multi-step code changes and even submit PRs on their own, which lowers the barrier for newcomers to contribute. A lower cost of producing contributions, however, does not mean a lower cost of reviewing them. Projects still have to spend maintainers’ attention judging code quality and fit with the project, and reviewers are asking who should bear this cost~\citep{yang2026ban,rahman2026pays}. Automation on the review side did not begin with GenAI. Traditional bots have long run builds, checked license agreements, and greeted first-time contributors~\citep{wessel2018power}. GenAI review tools extend the scope of automated responses with stronger code understanding and generated feedback~\citep{adalsteinsson2025rethinking,yu2025finetuning,lin2026leveraging}. In our data, the share of newcomers’ first PRs that received a response from a GenAI reviewer rose from 0.9\% in 2023–2024 to 19.9\% in 2025–2026, and to about a third by mid-2026. GenAI review tools may help projects share part of the review workload, but whether they meet newcomers’ need for support~\citep{tan2025mentor} remains to be examined. Figure~\ref{fig:intro-cases} illustrates the experiences of two newcomers whose first PRs received GenAI responses but no human response. One wondered whether the project wanted their contribution, and the other withdrew their PR after waiting a month for a human~review.

Such observations raise the question, Can GenAI responses support newcomers in the same way as human responses? And as coding agents become more widespread, does human support still matter for newcomers who use them to prepare their first PRs? We examine these questions with respect to three aspects, namely, reach, content, and subsequent contributions. \emph{Reach} concerns whether a first PR receives a response, how soon, and from which type of responder.\footnote{We use \emph{newcomer} for a developer who opens a first PR to a given repository, regardless of the developer’s activity elsewhere. A \emph{response} is a comment or review posted by an account other than the author’s while the PR is open, before it is merged or closed for the last time.} \emph{Content} concerns the support that responses during review provide to the newcomer, such as guidance on the code change, project context, and social support. \emph{Subsequent contributions} refer to the additional PRs a newcomer opens in the same repository within 12~weeks of their first PR~\citep{ouf2026same}. Common responsiveness measures, such as time to first response and the share of PRs answered, capture only reach. GenAI reviewers comment directly on the code change, so counting their responses alongside human ones seems reasonable. However, if GenAI responses keep these measures steady while human reach declines, yet do not provide the same support as human responses or are less strongly associated with subsequent contributions, these measures will overstate how well projects respond to newcomers. We call this gap the \emph{responsiveness illusion}.

Research on newcomers has recognized the importance of distinguishing human from automated responses when assessing project responsiveness. Hasan et~al.~\citep{hasan2023understanding} found that bots often respond first to PRs and recommended separating human from bot responses when measuring time to first response. Meanwhile, research on automation has examined how bots change PR workflows~\citep{wessel2018power,wessel2020effects} and, more recently, PRs authored by AI~\citep{watanabe2026use,gao2026autopilot,duma2026reviews} and the project-wide effects of adopting AI tools~\citep{he2026speed,xu2026decoupling,afroz2026slop}. Studies of GenAI reviewers have focused mainly on the review process and its outcomes, including comment adoption, review efficiency, and whether agent-authored PRs are merged~\citep{cihan2025automated,chowdhury2026industry}. What remains less clear is how the spread of GenAI review is changing newcomers’ experiences with their first PRs and what this means for their subsequent contributions.

As we illustrate in Figure~\ref{fig:overview}, to address this gap, we studied the first PRs of 266,584 newcomers in 718 GitHub repositories. We compared the \emph{baseline period} (January 2023 to July 2024), before coding agents and GenAI review tools became widespread, with the \emph{focal period} (January 2025 to July 2026), when both spread rapidly. We attributed 1,018,907 of the 1,032,371 responses posted within the 31-day response window to humans, traditional bots, or GenAI reviewers, coded their content, and compared each responder type’s reach, response time, and content between the two periods. For the 148,634 newcomers who opened their first PR in the focal period, we then examined how each kind of response was associated with the PRs they opened in the same repository over the next 12~weeks. We ask three research questions:

\begin{figure}[!t]
  \centering
  \includegraphics[width=\linewidth,trim={0bp 0bp 0bp 0bp},clip]{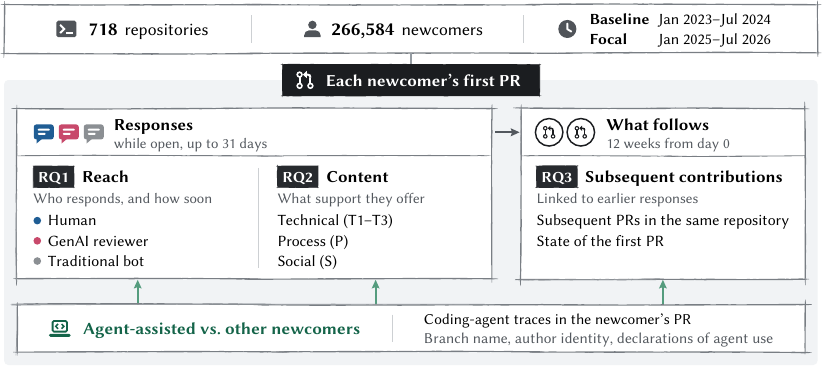}
  \caption{Overview of the study design.}
  \Description{The sample covers 266,584 newcomers in 718 repositories over two periods. For each first PR we classify responders and code the support in each response before closure within 31~days. We count subsequent PRs by the same developer in the same repository over 12~weeks from submission and track the first PR's state. For first PRs opened in the focal period, we check the original branch name, author identities, and declarations for signs of coding-agent use.}
  \label{fig:overview}
\end{figure}

\par\addvspace{2pt}\noindent
{\spaceskip=.235em plus .09em minus .09em\relax \looseness=-1 \textbf{RQ1. Who responds to newcomers’ first PRs, how soon, and how does this differ between the two periods?} Within repositories, we compare how many newcomers humans, traditional bots, and GenAI reviewers answered, how soon they answered, and how the human supply changed, and we examine how agent-assisted newcomers, whose first PR carried traces of a coding agent, were answered. Our results show that being answered no longer meant being answered by a person: the share of newcomers answered barely changed (88.0\% vs.~87.4\%), but the share answered by a human fell from 74.8\% to 64.3\% as the number of newcomers grew faster than the number of people who answered them. Agent-assisted newcomers were less likely than other newcomers to receive a human response.\par}

\par\addvspace{2pt}\noindent
\textbf{RQ2. What support do these responses provide, and how is it divided among humans, traditional bots, and GenAI reviewers?} We code the technical, process, and social support that each response provides, compare the responder types at the newcomer level, and compare the support that agent-assisted and other newcomers received. Our results show that newcomers increasingly received support from automated responders. Although a smaller share of newcomers received a human response, the support humans provided to those they answered changed little between periods. GenAI reviewers provided technical support to a larger share of the newcomers they answered than humans did (69.8\% vs.~58.5\%) but seldom gave social support. Among newcomers answered by a human, agent-assisted newcomers were not significantly less likely than others to receive any type of support, and more likely to receive technical and process support.

\par\addvspace{2pt}\noindent
\textbf{RQ3. How are these responses associated with newcomers’ subsequent contributions, and do the associations differ for agent-assisted newcomers?} In the focal period, human responses were associated with more subsequent PRs, with an incidence rate ratio (IRR) of 1.90. When no human had responded, we found no such association for GenAI responses. Human technical support was also associated with more subsequent PRs. We found no such association for GenAI technical support, and the difference between the two was significant, even with the first PR’s state held fixed. For agent-assisted newcomers, human responses and human technical support were also associated with more subsequent PRs.

Overall, by following newcomers from the responses they receive to their subsequent contributions, this paper reveals a \emph{responsiveness illusion} that accompanies the spread of GenAI review. We make three contributions.

\begin{list}{\textendash}{%
  \settowidth{\labelwidth}{\textendash}%
  \setlength{\labelsep}{0.2em}%
  \setlength{\leftmargin}{\parindent+\labelwidth+\labelsep}%
  \setlength{\itemsep}{0pt}%
  \setlength{\parsep}{0pt}%
  \setlength{\topsep}{1pt}%
  \setlength{\partopsep}{0pt}%
}
  \item We extend the separation of human and bot responses to GenAI reviewers and measure reach at the newcomer level, revealing a decline in human reach masked by \mbox{steady response rates.}{\emergencystretch=1em\par}
  \item We use a codebook that separates technical, process, and social support to compare what humans, traditional bots, and GenAI reviewers provided to newcomers, showing that technical support increasingly came from automated responders alone.
  \item We relate each subsequent PR to the responses the newcomer had already received and compare newcomers both with one another and with themselves. Human responses were associated with more subsequent PRs, whereas GenAI responses showed no such association when no human had responded. Human technical support was also associated with more subsequent PRs, a pattern we did not observe for GenAI technical support.
\end{list}

The dataset, coding materials, tools, and the analysis code\footnote{\ReplicationLink{}} are shared to facilitate replication and further studies. The rest of the paper is organized as follows. Section~\ref{sec:2} reviews related work and Section~\ref{sec:3} describes our research methods. Sections~\ref{sec:4}, \ref{sec:5}, and~\ref{sec:6} answer RQ1, RQ2, and RQ3, respectively. Section~\ref{sec:7} discusses the findings and their implications. Section~\ref{sec:8} analyzes threats to validity, and Section~\ref{sec:9} concludes the paper.

%% file: sections/02-related-work.tex
\section{Background and Related Work}\label{sec:2}

Our study sits where three lines of research meet: newcomers’ first contributions and the responses they receive, automation in pull-request review, and AI-authored contributions and the review burden. We review them in turn and then explain how our study connects them.

\subsection{Newcomers’ First Contributions and the First Response}\label{sec:2-1}

Newcomers to OSS face technical, process, and social barriers~\citep{steinmacher2015systematic}. Social barriers concentrate in the first contribution, where newcomers report receiving no answer, late answers, or impolite answers~\citep{steinmacher2015social}. Many contributors to popular projects contribute only once~\citep{pinto2016more}, and many developers whose PRs were never accepted made only one attempt; around 30\% of those surveyed said that nonacceptance had demotivated them or kept them from submitting another PR~\citep{steinmacher2018almost}. Newcomers’ early experiences help predict whether they become long-term contributors~\citep{zhou2015stay,turzo2025first}. Ouf and Guizani~\citep{ouf2026same} further found that contributors who remained steadily active over their first 12 weeks tended to stay longer than those whose activity was concentrated in the first few weeks.

Code review is also a channel through which newcomers learn about a project. Reviewers share knowledge by explaining their suggestions~\citep{bacchelli2013expectations,widyasari2025explaining}, a form of implicit mentoring~\citep{feng2022mentoring}. In a design study, 19 OSS newcomers envisioned AI mentors that could recommend suitable projects and assess the difficulty of issues~\citep{tan2025mentor}. Project managers also consider their ties to the submitter when assessing a PR~\citep{tsay2014influence}, and such ties have been linked to both project choice~\citep{casalnuovo2015developer} and sustained participation~\citep{qiu2019going}. Whether newcomers are treated differently during review is less clear. Across 60 OSS projects, Kovalenko and Bacchelli~\citep{kovalenko2018code} found no consistent differences between newcomers and more experienced developers in the number of reviewers or comments, the duration of review, or the time to first comment. Only a lower merge rate for newcomers’ changes, by 12–19\% depending on the ecosystem, held across most projects.

The responses newcomers receive to their first contribution have also been linked to their continued participation. In online newsgroups, newcomers who received a reply to their first post were more likely to post again~\citep{joyce2006predicting}. Studies of OSS mailing lists have examined the timeliness and tone of replies to newcomers’ first messages~\citep{jensen2011joining}. PR acceptance has been linked to future contributions~\citep{legay2018impact}. Assavakamhaenghan et~al.~\citep{assavakamhaenghan2023first} found that interaction on a newcomer’s first PR was also positively associated with future contributions, although a prompt or positive first response was not significantly associated with further interaction on that PR. Hasan et~al.~\citep{hasan2023understanding} found that newcomers who received their first human response within a day were more likely to contribute again than those who received it later.

\subsection{Automation in Pull-request Review: From Bots to GenAI Reviewers}\label{sec:2-2}

Bots have been part of pull-based development for more than a decade. They run continuous integration, check license agreements, update dependencies, and greet first-time contributors~\citep{wessel2018power}. Some, known as \emph{code review bots}, report the results of static-analysis, style, and coverage checks; their adoption was followed by more merged PRs but less communication between contributors and maintainers~\citep{wessel2022gatekeepers}. Bot noise can also confuse and discourage newcomers~\citep{wessel2021disturb}. Because bots and humans share the same interfaces, identifying bots is itself a research problem~\citep{dey2020detecting,golzadeh2021ground}.

GenAI has extended automated review from reporting the results of checks to commenting on the change itself. Research on automating review comments has moved from pre-trained models~\citep{tufano2022using,li2022automating} to LLM-based reviewers that explain the issues they detect~\citep{yu2025finetuning}, and such reviewers are now deployed in practice. Several studies examine how developers receive their comments. In a field experiment, developers generally preferred AI-led reviews, with preferences depending on reviewers’ familiarity with the codebase and the severity of the PR~\citep{adalsteinsson2025rethinking}. Whether developers act on a comment depends partly on its form and accuracy. Concise comments and those containing code snippets were more likely to lead to code changes in a study of 16 AI review actions for GitHub workflows~\citep{sun2026does}, and developers in 342 Python repositories were less likely to act on lengthy or complex comments~\citep{cynthia2026responses}. Among 31,073 CodeRabbit comments that drew developer feedback, 36.4\% were accepted, and false positives and intentional design trade-offs were the most common reasons for rejection~\citep{lin2026coderabbit}.

Other studies compare AI reviewers with human ones. In 300 OSS projects, comments by AI agents were far more verbose than those by humans, their code suggestions were adopted less often, and most conversations they initiated ended after the first round of review. Human reviewers, in contrast, also gave feedback on understanding, testing, and knowledge transfer~\citep{zhong2026synergy}. Among PRs authored by coding agents, those reviewed only by code review agents were merged less often than those reviewed only by humans~\citep{chowdhury2026industry}.

Automated review does not necessarily shorten the time to a PR decision or reduce maintainers’ workloads. In an industrial deployment, developers marked 73.8\% of automated review comments as resolved, yet the average time to close a PR rose~\citep{cihan2025automated}. Across 1.02 million reviewed PRs in 207 GitHub projects, reviews initiated by AI agents or involving several of them were associated with faster decisions under two of three adoption patterns, but not with better review quality~\citep{zhong2026agentic}. After repositories adopted GitHub Copilot’s reviewer, maintainers initially received more PRs and faced a heavier review load. Over time, contributions from humans declined while PRs from bots continued to increase~\citep{xu2026reviewer}.

\subsection{AI-authored Contributions and the Review Burden}\label{sec:2-3}

Coding agents have spread rapidly on GitHub since 2025~\citep{robbes2026agentic}, and datasets such as AIDev~\citep{li2026aidev} allow researchers to trace how agent-authored PRs are reviewed and merged. Watanabe et~al.~\citep{watanabe2026use} compared 567 PRs created using Claude Code with PRs submitted by the same authors without it. The former were merged less often (83.8\% vs. 91.0\%), although similar shares of merged PRs underwent no further changes (54.9\% vs. 58.5\%). Where reasons for rejection were given, project considerations such as an alternative solution or the scope of the change were more common than code defects. Even a merged PR may have received no human review. Many agent-authored PRs receive no review, and AI agents provide most of the reviews that do occur~\citep{duma2026reviews}. Some repositories even merge such PRs automatically~\citep{branco2026lgtm}. Feedback also varies with contributors’ prior code ownership. Contributors without prior ownership received the most feedback on human-authored PRs but the least on AI co-authored PRs, about 80\% of which were merged without explicit review~\citep{gao2026autopilot}.

The cost of reviewing AI-assisted contributions has also been studied. In Microsoft-owned OSS projects, the productivity gains that followed the introduction of GitHub Copilot came mainly from less experienced contributors, while core developers reviewed more code and produced less of their own~\citep{xu2025aiassisted}. In review conversations, human reviewers exchanged 11.8\% more rounds on AI-generated than on human-written code~\citep{zhong2026synergy}. Mentors in Google Summer of Code reported that entry contributions had become weaker evidence of what newcomers could do, and that verifying contributors’ work took time away from mentoring~\citep{xing2026mentorship}. How much effort reviewers are willing to invest also depends on whether contributors visibly take responsibility for their changes. In a survey of 239 practitioners, Rahman et~al.~\citep{rahman2026pays} found that reviewers did not reject PRs simply because AI had been used. For newcomers, participation in the current review mattered more than profile or reputation. When reviewers suspected that a newcomer had submitted an AI-assisted drive-by PR, more than half would first ask the newcomer to demonstrate their understanding of the change. Project policies on AI contributions range from bans to disclosure and accountability rules~\citep{yang2026ban,hora2026permit}, and some projects restrict who may submit implementation PRs~\citep{robles2026stewardship}.

GenAI may also change how OSS projects operate. Feng et~al.~\citep{feng2026charting} outline potential changes in software development practices, documentation, community engagement, and governance. Empirical studies have linked the adoption of AI coding tools to short-term gains in development speed and lasting increases in code complexity~\citep{he2026speed}. Turning to community participation, Afroz et~al.~\citep{afroz2026slop} found that as contribution volume grew in 2025, the merge rate of PRs from one-time contributors fell 18\% below a modeled counterfactual. Other studies have examined newcomer participation directly and found no detectable decline in newcomer inflow or retention~\citep{xu2026decoupling} or in the share of newcomers~\citep{zhang2026augmentation} following the adoption of coding agents.

\subsection{Knowledge Gap and Positioning}\label{sec:2-4}

Each of these lines of research covers part of our question: studies of first responses follow newcomers but predate GenAI reviewers, studies of automated review observe bots and GenAI reviewers but not the newcomers they answer, and studies of AI-authored contributions concern AI on the author’s side. To our knowledge, no prior study follows individual newcomers while separating human, traditional-bot, and GenAI responses, examining what those responses provide, and relating them to the newcomer’s subsequent contributions. Our study does so for newcomers’ first PRs and treats their use of coding agents as a further point of comparison.

%% file: sections/03-study-design.tex
\section{Methodology}\label{sec:3}

We conducted a repository-mining study of newcomers’ first PRs in two periods (Figure~\ref{fig:overview}). This section describes the data collection, defines the key measures, and outlines the analysis for each research question. Sections~\ref{sec:4}--\ref{sec:6} present the details of each analysis alongside the results.

\subsection{Data Collection}\label{sec:3-1}

From September to October 2026, we collected repository metadata, PRs, responses, commits, timeline events, and edit histories through GitHub’s REST and GraphQL APIs. Table~\ref{tab:dataset} summarizes the dataset for each period.

\textbf{Repositories.} The study covers active and widely visible software projects. A repository qualified if it was public, was not a fork or mirror, was neither archived nor disabled, had at least 1,000 stars at the time of selection, and had been created by January 1, 2022, so that it was at least a year old when the baseline period began. Its primary language had to be one of the following 11 popular programming languages: C, C\#, C++, Go, Java, JavaScript, PHP, Python, Ruby, Rust, or TypeScript~\citep{robbes2026agentic}. Finally, to ensure sustained activity across both periods, it had to average at least 50 new PRs and 10 merged PRs per month in each calendar year from 2023 to 2026 (computed over January–July for 2026). A total of 718 repositories met these criteria and had the data required for cross-period comparisons.

\input{tables/table1}

\textbf{Newcomers.} A developer is a newcomer to a repository when they open their first-ever PR there. A developer who does so in several repositories counts as a newcomer to each. The sample includes all first PRs opened in these repositories during the two periods that we could retrieve through the API and attribute to identifiable individuals rather than bot accounts. In total, we counted 266,584 newcomers.

\textbf{Periods.} We assign newcomers to periods by the date they opened their first PR. The use of coding agents on GitHub grew rapidly from March 2025~\citep{robbes2026agentic}. GenAI review tools also spread rapidly during this time. In our data, the share of newcomers who received a GenAI response rose from 1.9\% in January 2025 to 33.1\% in July 2026 (Figure~\ref{fig:genai-reviewer-monthly}). We therefore chose January 2025 to July 2026 as the focal period. Ending the period in July also allowed us to follow every newcomer for a full 12~weeks. To match the two periods in length and calendar months, we shifted the focal period back two years to define the baseline period, from January 2023 to July 2024. Language-model tools were already available during the baseline period, but coding agents and GenAI review tools were not yet widespread. The sample comprised 117,950 newcomers in the baseline period and 148,634 in the focal period.

\textbf{Responses.} A response is any comment or submitted review on a first PR by an account other than its author while the PR is open, strictly before its merge or final close. Reviews count even when they contain no text, whereas the merge or close that ends a PR does not count as a response. For each first PR, we collected comments, reviews, and inline comments, using GitHub’s metadata to link each inline comment to its parent review so that each review action counts as a single response. Because first PRs stay open anywhere from hours to months, counting all responses until closure would compare newcomers over unequal durations. We therefore restrict response counting to a 31-day \emph{response window} after PR creation; a PR still open at day 31 remains under review, though later responses are not counted. We set this length before final sample filtering based on time to first response: its 90th percentile was 55.5~hours in the baseline period and 47.8~hours in the focal period, so rounding the larger value up to three days and adding four weeks for later review rounds yields 31~days. Compared with all pre-closure responses over 12~weeks, the 31-day window captured 97.6\% (baseline) and 96.3\% (focal) of newcomers’ first human responses, 99.0\% and 97.8\% of their first GenAI responses, and 90.7\% and 89.5\% of all responses, supporting a uniform window across both periods. To limit coding volume, we kept at most the first 20 responses to each PR in chronological order within the window. In the two periods, only 1.6\% and 1.7\% of first PRs, respectively, reached this cap.

\subsection{Key Measures}\label{sec:3-2}

\subsubsection{Responder Types}\label{sec:3-2-1}

We classified each response by its posting account (Appendix~\ref{app:a}). \emph{GenAI reviewers} are accounts of code review tools that generate review feedback with language models, covering what prior work refers to as LLM-based, AI, and agentic code reviewers~\citep{zhong2026synergy,zhong2026agentic}. Because no published list covers 2024–2026 tools, we compiled candidates from known GenAI review applications, accounts with AI-related name stems, and 150 of the most active named GitHub bot accounts by response count. Verifying each candidate against official documentation and sample comments yielded 56 accounts, including ordinary user accounts running project-specific AI reviewers. The four tools reaching the most newcomers were GitHub Copilot’s pull-request reviewer, CodeRabbit, Gemini Code Assist, and Greptile.

\emph{Traditional bots} are other automated accounts, such as continuous integration, license-agreement, static-analysis, dependency, security, and triage bots~\citep{wang2022specialized}. They include all remaining GitHub bot accounts, user accounts on a public bot list~\citep{chidambaram2025bot}, and frequent user accounts manually confirmed as automation from their naming patterns or templated comments. After setting aside deleted and other unidentifiable accounts (labeled \emph{unknown}), we classified all remaining accounts as \emph{human} responders. Responses from unknown accounts (0.6\% in the baseline period and 1.9\% in the focal period) count toward the overall response rate and response time in RQ1, but are excluded from all human and automated responder measures, including those used in RQ3.

\subsubsection{Response Content}\label{sec:3-2-2}

Drawing on studies of newcomer onboarding~\citep{steinmacher2015systematic,steinmacher2015social,steinmacher2019let,steinmacher2016overcoming}, we distinguish three types of support in our codebook (Table~\ref{tab:codebook}). \emph{Technical support} (T) addresses the code change. \emph{Process support} (P) concerns the contribution workflow and the repository’s rules, including rules on disclosing AI use and verifying AI-generated changes. \emph{Social support} (S) includes explicit expressions of warmth or appreciation, such as welcoming newcomers, thanking them for their effort, praising their work, offering reassurance, or encouraging them to keep contributing. A response can carry several codes.

In classifying technical support, we drew on Widyasari et~al.’s~\citep{widyasari2025explaining} distinction between suggestions and explanations in code reviews and their classification of explanations. T1 covers actionable feedback on the current change, such as identifying a defect or a gap in test coverage or suggesting a specific modification. Feng et~al.’s~\citep{feng2022mentoring} interviews on implicit mentoring suggest that when developers explain the rationale for a change, they may also share knowledge about the system beyond what is needed to resolve the immediate issue. In our codebook, we distinguish T2 from T3 by the scope of the explanation. T2 focuses on the change itself, including the cause of a problem in the code, the direct benefit of a proposed modification, or how the code behaves under specific conditions. T3 covers knowledge that extends beyond the local change, including technical rules or principles, similar implementations, and implications for project design, future maintenance, or system evolution.

\input{tables/table2}

The coding unit is a single response. For a comment, the input consists of its body. For a review, we combine its body with up to the first 10 inline comments and assign one set of codes to the entire review. Before applying the response and length limits, we excluded content explicitly marked as spam by the GitHub API. To keep inputs within the model’s context limit, we retained only the first 5,000 characters of each body and the first 2,500 characters of each inline comment. A deterministic rule assigned no code to 87,269 responses with no text to code (including 86,956 reviews with neither a body nor inline comments). All remaining responses were coded against the codebook using gpt-6-luna at low reasoning effort; the prompt is in the replication~package.

To validate the automated coding, two authors independently coded a stratified random sample of 150 responses from those sent to the model, 50 per responder type. Table~\ref{tab:validation} reports agreement between the two authors before adjudication and the performance of automated coding against the adjudicated labels.

\input{tables/table3}

\subsubsection{Subsequent Contributions and First-PR State}\label{sec:3-2-3}

We define subsequent contributions as any additional PRs a newcomer opened in the same repository from day 0 through day 83 after the first PR’s creation (12~weeks). We start tracking at creation because newcomers may open additional PRs before the response window ends. Newcomers who opened their first PR in the focal period submitted 209,220 subsequent PRs, 58\% of them within the response window. Activity over a newcomer’s first 12~weeks has been linked to retention~\citep{ouf2026same}. Tracking newcomers for longer while keeping the duration uniform would have required ending the focal period earlier, excluding newcomers who joined as coding agents and GenAI reviewers became more widespread. Accordingly, we study short-term subsequent contributions rather than long-term retention.

Some subsequent PRs repeat the first PR rather than add new work, such as resubmissions of the same change or backports to another branch. We flagged these possibly repeated PRs with deterministic rules (full rules in the replication package). Possible backports include PRs that target a non-default branch, carry a backport or release marker in the title, or reference the first PR while modifying nearly the same files (file-path Jaccard $\ge 0.80$). Possible resubmissions include PRs that modify largely the same files as the first PR (Jaccard $\ge 0.50$), have a nearly identical title (normalized similarity $\ge 0.90$), or use words such as \emph{replaces} or \emph{reopens} in their description. Together, these rules flagged 23.2\% of the 209,220 subsequent PRs. Our main analysis counts all subsequent PRs, whereas a robustness check excludes the flagged ones (leaving 160,719). The rules are deliberately broad to make this check stricter, even though they may also flag some new contributions.

We also recorded whether each first PR was merged or finally closed, when this occurred, and which account performed the action, where identifiable from GitHub’s records. At any given time, a first PR’s \emph{state} is open, merged, closed by its author, or closed by others, with a merge taking precedence over any later close. In RQ3, we use this state to examine whether acceptance of the first PR accounts for the associations between responses and subsequent contributions.

\subsubsection{Agent-assisted First PRs}\label{sec:3-2-4}

A first PR is marked as \emph{agent-assisted} if it carries an explicit trace of a coding agent. Because coding agents only became widespread in 2025, we limit this analysis to the focal period. Following Robbes et~al.~\citep{robbes2026agentic}, we link each PR to its commits and inspect branch names, author identities, and declarations of agent use in commit messages. Drawing on Li et~al.’s~\citep{li2025rise} construction of AIDev, our search also covers PR descriptions, a field Robbes et~al. did not inspect. We further updated Robbes et~al.’s list to include newer agents they had not covered, expanding and manually verifying the matching rules against official documentation and traces observed in public repositories (Appendix~\ref{app:b}). PRs opened by bot accounts were excluded before identifying newcomers because, when a cloud agent opens a PR under its own account, the PR author field alone cannot reliably identify the person who invoked it or establish whether they were new to the~repository.

Because review can add or erase traces, we reconstructed each first PR as it existed at creation. We recovered its initial description from edit history and, to separate the original submission from later revisions~\citep{jiang2022developers}, retained commits whose committer date was no later than PR creation~\citep{dey2020effect,haque2026empirical}. This cutoff fails when a branch is rewritten during review, because force-pushes and rebases replace the original commits. Among first PRs with complete current commit lists, 39,284 had no commits dated at or before PR creation. Following prior work that pairs head commits before and after each force-push~\citep{sun2026recovering}, we traced force-push events to the replaced head commits and walked their parent commits to recover the overwritten history. This step recovered creation-time commits for 28,812 of these PRs.

Agent status remained undetermined for 11,620 of the 148,634 newcomers in the focal period (7.8\%), almost all because their creation-time commits could not be recovered and no other channel showed agent use. We did not use current commits to resolve undetermined cases. Among newcomers with determined status, 8,039 (5.9\%) were agent-assisted (Figure~\ref{fig:agent-assisted-monthly}).

\subsection{Analysis Overview}\label{sec:3-3}

\textbf{Period comparisons (RQ1 and RQ2).} RQ1 and RQ2 cover all 266,584 newcomers. We compare the two periods within the same repositories to account for changes in how newcomers were distributed across repositories. We use linear probability models with repository fixed effects to estimate how the probability of receiving a response (RQ1) or each type of support (RQ2) changed between periods, and report the estimates with 95\% confidence intervals. For RQ2, we also separate changes in how widely humans reached newcomers from changes in what they provided to those they reached.

\textbf{Associations with subsequent contributions (RQ3).} Our main RQ3 analyses draw on the 148,634 newcomers in the focal period. Because newcomers may open subsequent PRs before a response arrives, we update response and support indicators daily and relate each subsequent PR only to responses received before the day it was opened. We use Poisson regression to make two comparisons. Between newcomers, we compare those who had and had not received a given type of response or support in the same repository, adjusting for observed newcomer characteristics. Within newcomers, we compare each newcomer’s rate of subsequent PRs before and after they received a given type of response or support, accounting for stable characteristics of the newcomer and their first PR. We also examine whether the associations persist when we hold the first PR’s state fixed and assess their sensitivity to alternative specifications.

\textbf{Agent-assisted newcomers.} For each research question, we compare agent-assisted and other newcomers whose agent status could be determined in the focal period. Because the use of coding agents and GenAI review tools varied across repositories and over time, RQ1 and RQ2 compare the two groups within the same repository and quarter. In RQ3, we use interaction terms to test whether the associations of responses and support with subsequent contributions differ between the groups.

%% file: tables/table1.tex
\begin{table}[!t]
\centering
\caption{Dataset overview.}
\label{tab:dataset}
\small
\setlength{\tabcolsep}{4pt}
\renewcommand{\arraystretch}{1.08}
\begin{tabularx}{\linewidth}{@{}Y>{\centering\arraybackslash}p{.226\linewidth}>{\centering\arraybackslash}p{.244\linewidth}@{}}
\toprule
 & \textbf{Baseline\newline (Jan 2023–Jul 2024)} & \textbf{Focal\newline (Jan 2025–Jul 2026)} \\
\midrule
Repositories & 718 & 718 \\
Newcomers (first PRs) & 117,950 & 148,634 \\
Responses in the response window & 453,061 & 579,310 \\
\addlinespace[2pt]
Human / GenAI reviewer / traditional bot\newline (\% of responses, excluding unknown) & 69.0 / 0.4 / 30.6 & 56.1 / 10.8 / 33.1 \\
\addlinespace[2pt]
Newcomers answered in the response window & 88.0\% & 87.4\% \\
Subsequent PRs within 12~weeks & 142,540 & 209,220 \\
Newcomers with at least one subsequent PR & 36,026 (30.5\%) & 48,641 (32.7\%) \\
\addlinespace[2pt]
Agent-assisted first PRs & — & 8,039 \\
\bottomrule
\end{tabularx}
\end{table}

%% file: tables/table2.tex
\begin{table}[!htbp]
\centering
\caption{Codebook for response content.}
\label{tab:codebook}
\footnotesize
\setlength{\tabcolsep}{3pt}
\hyphenpenalty=1500
\renewcommand{\arraystretch}{1.06}
\begin{tabular}{@{}>{\raggedright\arraybackslash}p{.116\linewidth}>{\raggedright\arraybackslash}p{.189\linewidth}>{\RaggedRight\arraybackslash}p{.407\linewidth}>{\raggedright\arraybackslash}p{\dimexpr.288\linewidth-6\tabcolsep\relax}@{}}
\toprule
\textbf{Support type} & \textbf{Subtype} & \textbf{Definition} & \textbf{Example}\newline (constructed) \\
\midrule
\textbf{Technical}\newline \textbf{(T)} & \textbf{T1}\newline Actionable code feedback & Identifies defects, logic or edge-case errors, security or performance flaws, or test gaps in the current change, or proposes concrete code modifications, alternative implementations, or refactoring & \emph{``This fails on an empty list; please add a check.''} \\
\cmidrule(l){2-4}
 & \textbf{T2}\newline Change-\allowbreak specific explanation & Explains the immediate rationale of the current change: why the implementation fails or breaks a caller, the direct benefit of a proposed modification, or how the code behaves under specific inputs or conditions & \emph{``A context manager here closes the file even if parsing fails.''} \\
\cmidrule(l){2-4}
 & \textbf{T3}\newline Broader technical and project knowledge & Conveys knowledge beyond the local edit: design rules, API or protocol contracts, project conventions, and internal mechanisms; existing implementations or technical references; or architectural dependencies, compatibility constraints, design trade-offs, and maintainability implications & \emph{``We keep I/O out of the core module; adapters live in io/.''} \\
\midrule
\textbf{Process}\newline \textbf{(P)} & --- & Guides the author through contribution workflows and compliance rules: commit and PR formatting, changelogs, target branches, rebasing and squashing, continuous integration, CLA or DCO, newcomer checklists, and AI contribution policies such as disclosure and human verification & \emph{``Please sign the CLA and rebase on main.''} \\
\midrule
\textbf{Social}\newline \textbf{(S)} & --- & Welcomes, thanks, praises, reassures, or encourages the newcomer to keep participating & \emph{``Thanks for your first contribution!''} \\
\bottomrule
\end{tabular}
\end{table}

%% file: tables/table3.tex
\begin{table}[!htbp]
\caption{Interrater agreement and automated coding performance on 150 responses.}
\label{tab:validation}
\centering
\small
\setlength{\tabcolsep}{5pt}
\renewcommand{\arraystretch}{1.07}
\begin{tabular*}{\linewidth}{@{\extracolsep{\fill}}lcccc@{}}
\toprule
 & \multicolumn{1}{c}{\textbf{Two authors}} & \multicolumn{3}{c}{\textbf{Automated coding}} \\
\cmidrule(lr){2-2}\cmidrule(l){3-5}
\textbf{Code} & \textbf{\boldmath Cohen's $\kappa$} & \textbf{Precision} & \textbf{Recall} & \textbf{\boldmath $F_1$} \\
\midrule
T1 & 0.87 & 0.88 & 0.91 & 0.89 \\
T2 & 0.80 & 0.89 & 0.83 & 0.86 \\
T3 & 0.75 & 0.79 & 0.71 & 0.75 \\
P & 0.70 & 0.86 & 0.72 & 0.78 \\
S & 0.83 & 0.86 & 0.89 & 0.88 \\
\bottomrule
\end{tabular*}
\end{table}

%% file: sections/04-rq1-reach.tex
\section{RQ1: Who Responds to Newcomers’ First PRs?}\label{sec:4}

RQ1 examines reach, the first aspect in Section~\ref{sec:1}: whether newcomers’ first PRs were answered, how soon, and by which type of responder.

\subsection{Measures and Comparisons}\label{sec:4-1}

For each newcomer, we record whether the first PR was answered within the response window by any responder, by a human, by a GenAI reviewer, and by a traditional bot. To capture how soon newcomers were answered, we record which responder type answered first, the time to the first response and to the first human response, and the share of newcomers reached within 24~hours by any response, by a human or GenAI response, and by a human response. To compare the number of people who answered newcomers with the number of newcomers, we count the distinct human accounts that answered newcomers and how many newcomers each answered. We also measure how concentrated human responses were within each repository in each period: the share given by the most active person and by the three most active people.

\begin{figure}[!t]
  \centering
  \includegraphics[width=\linewidth,trim={0bp 3bp 0bp 5bp},clip]{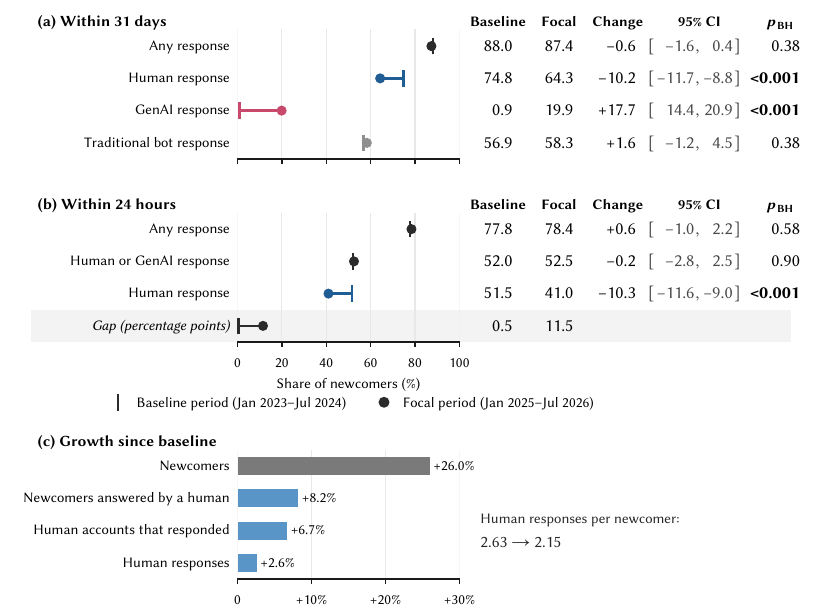}
  \caption{Changes in response rates and growth in newcomer and human response activity. (a) Within 31~days. (b) Within 24~hours. (c) Percentage growth in each count relative to the baseline period. In (a) and (b), Change is the estimated within-repository change in percentage points.\protect\newline Bold values indicate $p_{\mathrm{BH}} < 0.05$.}
  \Description{Three panels compare reach within 31~days, responses within 24~hours, and growth. Human reach fell from 74.8 to 64.3 percent while overall reach remained close to 88 percent.}
  \label{fig:reach}
\end{figure}

For each measure of whether newcomers were answered, the linear probability model uses the baseline period as the reference. The coefficient for the focal period is the estimated within-repository change in the probability of receiving a response. We report this change in percentage points with its 95\% confidence interval, alongside the raw shares for both periods. For the seven changes shown in Figure~\ref{fig:reach}, we correct $p$-values for multiple comparisons with the Benjamini–Hochberg (BH) procedure~\citep{benjamini1995controlling} and denote them $p_{\mathrm{BH}}$; confidence intervals are unadjusted. To compare agent-assisted newcomers with other newcomers in the focal period, we use repository-by-quarter fixed effects and adjust for newcomer covariates: account age, the number of prior public PRs and an indicator for having none, and the number of prior merged PRs. Account age and both PR counts enter as $\log(1+x)$. Standard errors in all these models are clustered by repository. For each repository, we define GenAI coverage as the share of its newcomers in the focal period who received a GenAI response. Among repositories with at least 30 newcomers in each period, we use Spearman rank correlations to relate the change in the share of newcomers answered by a human to newcomer growth and GenAI coverage, with 95\% confidence intervals from a bootstrap over~repositories.

\subsection{Reach and Response Time}\label{sec:4-2}

\subsubsection{Reach by Responder Type}\label{sec:4-2-1}

The share of newcomers who received a response was much the same in both periods, but the share who received a human response fell (Figure~\ref{fig:reach}a). Within repositories, the estimated change was $-0.6$~percentage points~(pp) [$-1.6$,~0.4] for any response and $-10.2$~pp [$-11.7$,~$-8.8$] for a human response. The decline does not depend on how unknown accounts are treated: counting all of them as human, the share answered by a human fell from 75.2\% to 66.7\%. The share of newcomers who received a GenAI response rose from 0.9\% to 19.9\% and reached 31.8\% in the second quarter of 2026, whereas the share who received a traditional-bot response changed little. The share answered by a human but not by a GenAI reviewer fell from 74.3\% to 51.3\%. In the focal period, 12.9\% were answered by both, and 6.9\% by a GenAI reviewer but no human. Overall, the share who received a response but none from a human rose from 13.1\% to 23.2\%. Newcomers who received a GenAI response but no human response accounted for about two-thirds of this increase. The share of newcomers answered only by traditional bots changed little, rising from 12.6\% to 14.8\%.

\subsubsection{Responsiveness Measures}\label{sec:4-2-2}

Time to first response is a common measure of how quickly a project responds~\citep{khatoonabadi2024predicting,zhang2025community}. In both periods, traditional bots gave the first response to about 59\% of answered newcomers. The median time to first response fell from 1.6 to 0.5~minutes. GenAI reviewers changed the measures that leave out traditional bots (Figure~\ref{fig:reach}b). The share of newcomers who received a human or GenAI response within a day stayed level (52.0\% and 52.5\%), while the share who received a human response within a day fell from 51.5\% to 41.0\%. Among newcomers who received a human response, the median time to the first human response rose from 8.1 to 11.1~hours. Whether these measures overstate how well projects respond to newcomers depends on what follows the responses.

\begin{findingbox}
\textbf{Finding 1.1:} The share of newcomers who received a response remained stable between periods. However, the share answered by a human fell from 74.8\% to 64.3\%, while the share answered by a GenAI reviewer rose from 0.9\% to 19.9\%.
\end{findingbox}

\subsection{Decline in Human Reach}\label{sec:4-3}

\subsubsection{Human Supply}\label{sec:4-3-1}

The number of human accounts that answered newcomers rose from 22,521 to 24,038 ($+6.7$\%), and human responses rose by 2.6\%. Each account answered about three newcomers per quarter in both periods. Concentration did not change either: in the median repository, the most active person gave about a third of human responses in both periods (33.4\% and 34.4\%), and the three most active about two-thirds. Over the same periods, newcomers increased by 26.0\%, and newcomers who received a human response by 8.2\%. Human responses per newcomer fell from 2.63 to 2.15 (Figure~\ref{fig:reach}c). A similar pattern of dilution was observed by Zhang et~al.~\citep{zhang2026augmentation} following the adoption of AI coding agents, with fewer distinct human contributors per PR.

\subsubsection{Repository-level Patterns}\label{sec:4-3-2}

At the repository level, the decline was concentrated in repositories where GenAI reviewers appeared. We grouped the 584 repositories with at least 30 newcomers in each period into four groups by GenAI coverage: 0\%, above 0\% and up to 10\%, above 10\% and up to 50\%, and above 50\%, pooling the newcomers within each group. In the three groups with GenAI responses, the share answered by a human fell by 10.6 to 11.9~pp, regardless of how many newcomers GenAI reviewers answered there, and by 1.5~pp in the 61 repositories where no GenAI reviewer appeared. Newcomers also grew faster in the repositories with GenAI responses, by 21\% to 55\% across the groups, against 12\% in those 61 repositories. Across the 584 repositories, the change in the share answered by a human was weakly correlated with newcomer growth ($\rho=-0.11$ [$-0.19$,~$-0.02$]) and with GenAI coverage ($\rho=-0.16$ [$-0.23$,~$-0.08$]). Since growth and GenAI review went together, our data cannot tell whether newcomer growth prompted projects to adopt GenAI review or whether adopting it reduced the share of newcomers who received a human~response.

\begin{findingbox}
\textbf{Finding 1.2:} The number of newcomers grew faster than the number of people who answered them. Each person answered about as many newcomers as before. The decline in human reach was concentrated in repositories where GenAI reviewers appeared.
\end{findingbox}

\subsection{Agent-assisted Newcomers}\label{sec:4-4}

In the focal period, agent-assisted newcomers were less likely than other newcomers to receive a human response (50.6\% vs.~64.0\%) and 13.1~pp more likely to receive a GenAI response. Compared within the same repository and quarter, as in Section~\ref{sec:4-1}, they were 7.7~pp [6.1,~9.2] less likely to receive a human response but no more likely to receive a GenAI response ($-0.5$~pp [$-1.8$,~0.8]). Only the difference in human reach was statistically significant after BH correction for these two comparisons. The gap in GenAI responses thus reflected whether the repositories used GenAI review at the time. Even after we excluded newcomers whose first PR carried traces of coding-agent use, human reach within repositories still fell by 9.5~pp [8.1,~11.0], so lower human reach among agent-assisted newcomers alone cannot explain the overall decline. In both periods, newcomers with no prior public PR were less likely than others to receive a human response. Within the same repositories, the decline between periods was also 2.5~pp [1.2,~3.9] larger for them. We return to agent-assisted newcomers in Sections~\ref{sec:5-5} and~\ref{sec:6-5}.

\par\addvspace{4pt}\noindent
{\interlinepenalty=10000 \rqanswer{1} Being answered no longer meant being answered by a person. The share of newcomers answered held steady (88.0\% vs.~87.4\%), but the share answered by a human fell from 74.8\% to 64.3\% as the number of newcomers grew faster than the number of people who answered them. Among newcomers who received a human response, the median time to the first one rose from 8.1 to 11.1~hours. GenAI reviewers came to answer about a third of newcomers by mid-2026. Agent-assisted newcomers were even less likely to receive a human response.\par}

%% file: sections/05-rq2-content.tex
\section{RQ2: What Do Responses Provide?}\label{sec:5}

RQ2 examines content, the second aspect in Section~\ref{sec:1}: what each responder type provided to newcomers, and how the sources of each kind of support changed between the periods.

\subsection{Measures and Comparisons}\label{sec:5-1}

For each responder type, we record which types of support a newcomer received from it within the response window (T, and within it T1–T3; P; S). For reviews, we code the body and inline comments but do not count the verdict itself (approval or request for changes) as support. To compare responder types, we take the newcomers each type answered and calculate the share who received each type of support from it.

We also examine the share of all newcomers who received each type of human support. This share can change between periods for two reasons: humans may answer a different share of newcomers (\emph{reach}), or the newcomers they answer may be more or less likely to receive that support (\emph{content}). We decompose the change into these two parts, calculating each with the other held at its average across the two periods. We use the linear probability models of Section~\ref{sec:4-1} to compare periods within repositories and to compare agent-assisted newcomers with other newcomers in the same repository and quarter. We apply the BH correction separately to these two sets of comparisons.

\subsection{Support by Responder Type}\label{sec:5-2}

\subsubsection{Three Roles}\label{sec:5-2-1}

\begin{figure}[!htbp]
  \centering
  \includegraphics[width=\linewidth,trim={0bp 6bp 0bp 8bp},clip]{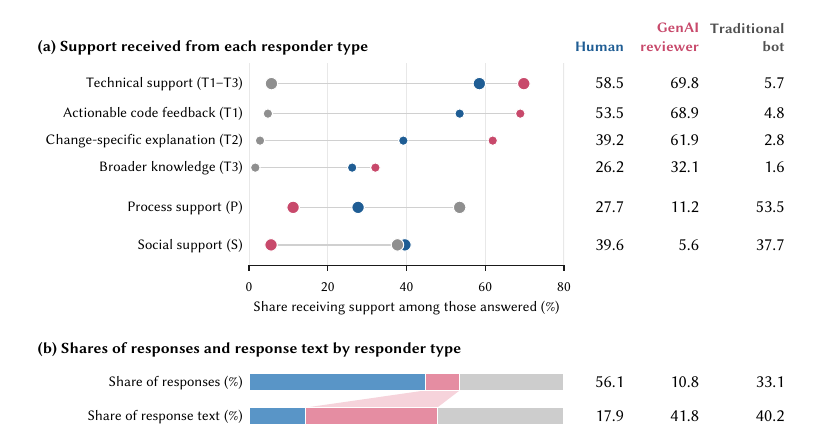}
  \caption{What each responder type provided in the focal period. (a) Share of the newcomers answered by a responder type who received each kind of support from it; a newcomer can receive more than one kind of technical support. (b) Each responder type’s share of responses and text, including retained inline comments.}
  \Description{Among those answered, GenAI reviewers provided technical support to 69.8 percent, humans to 58.5 percent and traditional bots to 5.7 percent.}
  \label{fig:support-by-responder}
\end{figure}

The three responder types provided different things (Figure~\ref{fig:support-by-responder}). GenAI reviewers were technical commenters. In the focal period, they provided technical support to 69.8\% of the newcomers they answered and wrote 41.8\% of the response text, 2.3 times as much as humans. They seldom welcomed or thanked newcomers. Traditional bots mostly posted process prompts, such as license-agreement and template checks, and greetings. Humans provided every kind~of~support.

\subsubsection{Kinds of Technical Support}\label{sec:5-2-2}

For all three responder types, actionable code feedback (T1) was the most common kind of technical support and broader knowledge (T3) the least common (Figure~\ref{fig:support-by-responder}a). GenAI reviewers gave every kind to a larger share of the newcomers they answered than humans did. The gap was largest for explanations of the change (T2), 61.9\% against 39.2\%, and smallest for broader knowledge, 32.1\% against 26.2\%; for T1 it was 68.9\% against 53.5\%. Traditional bots seldom gave technical support of any kind (T1 4.8\%, T2 2.8\%, T3 1.6\%).

{\interlinepenalty=10000 We manually examined 100 responses labeled T3 on first PRs opened in the focal period, randomly sampling 50 from humans and 50 from GenAI reviewers. Repository-specific knowledge appeared in 36 human and 42 GenAI responses. Of these, 8 and 3, respectively, addressed the project’s history, the rationale behind its design or conventions, or its future directions. See the replication package for the sampled responses and our classifications.\par}

\subsubsection{Social Support}\label{sec:5-2-3}

Across all sources combined, social support was the only type to reach a smaller share of newcomers, down from 44.9\% to 41.9\%. Human social support fell from 31.7\% to 25.5\% of newcomers, and GenAI reviewers gave it to 5.6\% of the newcomers they answered. Overall,~the~share of newcomers who received no technical, process, or social support from any human rose from 43.2\% to 51.0\%.

\begin{findingbox}
\textbf{Finding 2.1:} The three responder types differed in the kinds of support they emphasized. GenAI reviewers were technical commenters. They gave every kind of technical support to a larger share of the newcomers they answered than humans did, above all explanations of the change, but seldom welcomed or thanked a newcomer. Traditional bots mostly posted process prompts and greetings. Humans primarily provided technical support, alongside social and process~support.
\end{findingbox}

\subsection{Sources of Support}\label{sec:5-3}

\subsubsection{Reach–Content Decomposition}\label{sec:5-3-1}

Among newcomers who received a human response, 57.3\% received technical support from a human in the baseline period and 58.5\% in the focal period. The share who received broader technical and project knowledge (T3) from a human was also stable (26.0\% and 26.2\%). Within repositories, the change in the share receiving technical support was not statistically significant ($+0.4$~pp [$-0.5$,~1.3]). The shares receiving social and process support moved in opposite directions, changing by $-3.5$~pp [$-4.9$,~$-2.1$] and $+1.3$~pp [0.1,~2.4], respectively.

For these newcomers, the average number of human responses fell slightly from 3.5 to 3.3, and that of human responders from 1.7 to 1.6. The number of types of support each newcomer received followed nearly identical distributions in the two periods. At the level of individual human responses, the share assigned each technical code changed little. The share coded T1 went from 36.3\% to 37.0\%, T2 from 20.9\% to 22.2\%, and T3 from 12.7\% to 13.0\%.

\begin{figure}[!t]
  \centering
  \includegraphics[width=.976\linewidth,trim={0bp 3bp 0bp 5bp},clip]{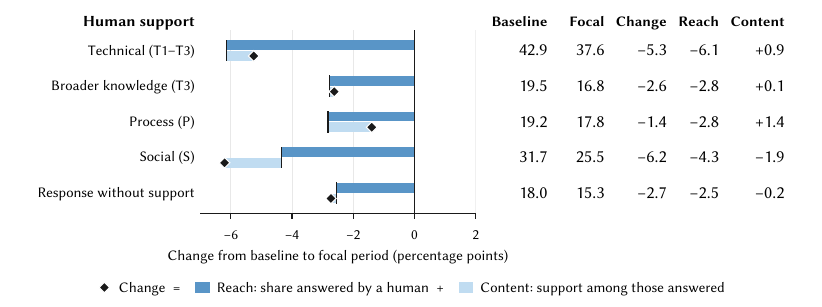}
  \caption{Changes in the share of all newcomers who received each type of human support, decomposed into reach and content. The last row covers newcomers who received human responses but no support from humans. Columns show shares in each period (\%) and the raw change in the pooled sample and its two components (percentage points). The components may not sum to the total because of rounding.}
  \Description{The reduction in human reach accounts for most of the drop in human support. Human technical support declined by 5.3 percentage points.}
  \label{fig:reach-content}
\end{figure}

Across all newcomers, however, the share receiving each type of human support fell (Figure~\ref{fig:reach-content}). This was largely because a smaller share of newcomers received a human response. The share receiving human technical support fell from 42.9\% to 37.6\%. Changes in response content ($+0.9$~pp) partly offset the decline attributable to reduced human reach ($-6.1$~pp). The share receiving T3 support from a human fell from 19.5\% to 16.8\%, again almost entirely due to the decline in human~reach.

\subsubsection{Automated-only Technical Support}\label{sec:5-3-2}

\begin{figure}[!t]
  \centering
  \includegraphics[width=\linewidth,trim={2bp 9bp 1bp 2bp},clip]{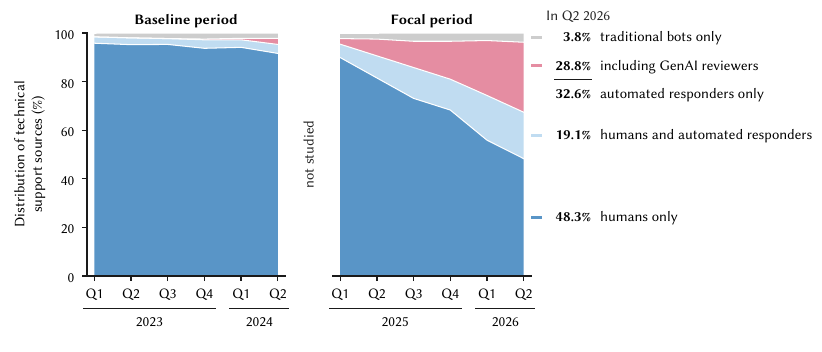}
  \caption{Sources of technical support by quarter, among newcomers who received any technical support. Quarters are those of the first PR; the labels at the right give the shares in the second quarter of 2026. We omit July 2024 and July 2026 because each would form a one-month quarter.}
  \Description{Stacked areas show shifts from human-only to mixed and automated-only technical support. In the second quarter of 2026, automated responders alone supplied technical support to 32.6 percent of its recipients.}
  \label{fig:technical-support-sources}
\end{figure}

The share of newcomers who received any technical support rose from 44.1\% to 47.4\% ($+2.6$~pp within repositories). Among them, the share who received it only from automated responders rose from 2.7\% to 20.6\%, climbing each quarter from 4.5\% in the first quarter of 2025 to 32.6\% in the second quarter of 2026 (Figure~\ref{fig:technical-support-sources}). Across all newcomers, this group grew from 1.2\% to 9.8\% ($+8.0$~pp within repositories). Among newcomers who received T3 support, the share who received it only from automated responders rose from 1.9\% to 25.3\%. Process support shifted the same way, from 52.1\% to 59.2\% only from automated responders, consistent with traditional bots handling workflow prompts.

\begin{findingbox}
\textbf{Finding 2.2:} The share of newcomers who received human support fell mainly because a smaller share received a human response. Among newcomers who received a human response, human support hardly changed apart from fewer thanks and welcomes. Technical support became more common overall, but for a growing share of newcomers it came only from automated~responders.
\end{findingbox}

\subsection{Newcomers Answered by Both}\label{sec:5-4}

Among newcomers in the focal period who received both human and GenAI responses, 86.5\% received a GenAI response before the first human response, with a median gap of 17.4~hours in those cases. Human responses rarely mentioned GenAI reviewers explicitly. Searching the bodies of human responses for GenAI reviewer account and tool names, we found that only 5.3\% of these newcomers had received such a mention. We drew a random sample of 20 from all name matches in human responses across both periods. In these responses, humans asked the newcomer to address or assess a GenAI reviewer’s comment, summoned a GenAI review or an AI agent themselves, or used a tool’s name in an unrelated sense.

\subsection{Agent-assisted Newcomers}\label{sec:5-5}

Among newcomers answered by a human, 58.6\% of agent-assisted newcomers and 57.1\% of others received human technical support. The corresponding shares were 29.9\% and 26.3\% for process support and 39.7\% and 39.2\% for social support. Compared within the same repository and quarter, as in Section~\ref{sec:4-1}, agent-assisted newcomers were 2.3~pp [0.5,~4.1] more likely to receive human technical support and 4.1~pp [2.4,~5.8] more likely to receive human process support. The difference in human social support was not significant ($-0.6$~pp [$-2.2$,~0.9]). Among newcomers answered by a GenAI reviewer, 70.7\% of agent-assisted newcomers and 68.8\% of others received GenAI technical support. The adjusted difference was not significant ($+2.0$~pp [$-0.3$,~4.2]). Among newcomers who received technical support, 34.9\% of agent-assisted newcomers received it only from automated responders, against 20.6\% of others. As with GenAI responses, this gap reflected whether the repositories used GenAI review at the time. Within the same repository and quarter, the gap narrowed to 0.6~pp [$-0.8$,~2.1]. Across both sets of comparisons, the BH correction did not change which differences were statistically significant at the 0.05 level.

\par\addvspace{4pt}\noindent
{\interlinepenalty=10000 \rqanswer{2} Technical support increasingly came from automated responders alone: among newcomers who received any, the share who received it only from them rose from 2.7\% to 20.6\%. Humans reached a smaller share of newcomers but gave those they answered much the same support as before. GenAI reviewers provided technical support to a larger share of the newcomers they answered than humans did (69.8\% vs.~58.5\%) but seldom gave social support, while traditional bots mostly posted process prompts and greetings. Among newcomers answered by a human, agent-assisted newcomers were not significantly less likely than others to receive any type of support, and more likely to receive technical and process support.\par}

%% file: sections/06-rq3-follow-up.tex
\section{RQ3: Which Responses Are Associated with Subsequent Contributions?}\label{sec:6}

RQ3 examines subsequent contributions, the third aspect in Section~\ref{sec:1}: how the responses were associated with the PRs that newcomers opened afterward in the same repository. Our main analyses use the focal period, in which both GenAI reviewers and agent-assisted newcomers were present. Section~\ref{sec:6-1} describes how we structure the data and compare newcomers both with one another and with themselves. Sections~\ref{sec:6-2} and~\ref{sec:6-3} relate responder types and support types to subsequent PRs. Section~\ref{sec:6-4} asks whether acceptance of the first PR explains these associations, Section~\ref{sec:6-5} whether they differed for agent-assisted newcomers, and Section~\ref{sec:6-6} reports robustness checks. The exposures and further specifications of each analysis are introduced where they are first used.

\subsection{Modeling Framework}\label{sec:6-1}

\subsubsection{Time Structure and Exposures}\label{sec:6-1-1}

\begin{figure}[!htb]
  \centering
  \includegraphics[width=.978\linewidth,trim={6bp 2bp 1bp 3bp},clip]{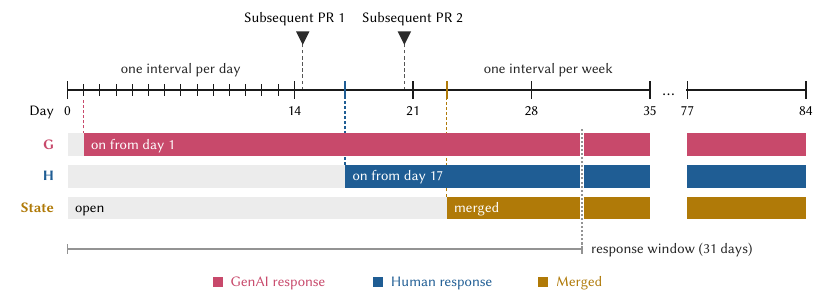}
  \caption{One possible timeline of responses and subsequent PRs. G and H indicate whether a GenAI reviewer and a human, respectively, had responded by the end of the previous day. State indicates the first PR’s state at the end of the previous day. In this example, splitting the interval by response time links the human response only to the second subsequent PR.}
  \Description{A timeline from day zero to day 84 shows two subsequent PRs, with a human comment between them. GenAI exposure starts on day one, human exposure on day 17, and the PR merges later.}
  \label{fig:intervals-exposures}
\end{figure}

For each newcomer, we count subsequent PRs opened in the same repository within 12~weeks of the first PR. We organize these 12~weeks as newcomer intervals over which all exposures are constant: one interval per day for days 0–13 and one per week thereafter, split on any day when an exposure or the first PR’s state changes. We use daily intervals in the first two weeks because most changes happen then: responses in the first 14~days account for 95\% of all changes in exposures. Each interval records its length in days and the number of subsequent PRs created within it (Figure~\ref{fig:intervals-exposures}). We use a common layout for recurrent events with time-varying covariates~\citep{andersen1982cox,ramjith2024recurrent}.

Exposures are indicators that change as responses arrive. We update them daily with a one-day lag. Their values on day $d$ reflect all responses received before that day began, so every exposure is zero on day 0. A response is never linked to a subsequent PR opened earlier or on the same day. Exposures remain fixed after day 31, when the response window ends.

\subsubsection{Comparison between Newcomers}\label{sec:6-1-2}

The first comparison is between newcomers: we relate each newcomer’s rate of subsequent PRs to the responses received so far and compare it with that of other newcomers in the same repository. We estimate Poisson pseudo-maximum-likelihood (PPML) models of the count $Y_{ik}$ of subsequent PRs opened by newcomer $i$ in interval $k$, with the log of interval length, $\log \ell_{ik}$, as an offset:
\begin{equation}\label{eq:1}
  \log \mathbb{E}[Y_{ik}] = \log \ell_{ik} + \beta^{\top} X_{ik} + \gamma^{\top} Z_i + \alpha_{r(i)} + \theta_{q(i)} + \tau_{b(k)}.
\end{equation}
$X_{ik}$ are the exposures, whose exponentiated coefficients are IRRs. $Z_{i}$ are the newcomer covariates of Section~\ref{sec:4-1} and agent status at submission, coded as agent-assisted, not agent-assisted, or undetermined. The fixed effects $\alpha_{r(i)}$, $\theta_{q(i)}$, and $\tau_{b(k)}$ account for newcomer $i$’s repository, the quarter in which their first PR was created, and the time band of interval $k$, respectively. Time since the first PR is divided into 24 bands, one per day for the first 14~days and one per week thereafter. PPML is consistent whenever the conditional mean is correctly specified, regardless of the distribution of the counts, and accommodates high-dimensional fixed effects~\citep{santossilva2006log,correia2020fast,santossilva2022log}. This comparison starts with all 148,634 newcomers.

\subsubsection{Comparison within Newcomers}\label{sec:6-1-3}

Maintainers may respond more readily to first PRs that are well prepared or fit the project, or that come from newcomers with ties to project members~\citep{tsay2014influence}. Such characteristics often cannot be measured at submission for all newcomers, so we cannot include them as covariates. We therefore also compare each newcomer with themselves, as Heilman~et~al.~\citep{heilman2027copilot} did for engineers’ weekly PR output. The within-newcomer models replace the newcomer covariates and the repository and quarter fixed effects of Equation~\eqref{eq:1} with a fixed effect $\delta_{i}$ for each newcomer:
\begin{equation}\label{eq:2}
  \log \mathbb{E}[Y_{ik}] = \log \ell_{ik} + \beta^{\top} X_{ik} + \delta_{i} + \tau_{b(k)}.
\end{equation}
$X_{ik}$ and $\tau$ are as in Equation~\eqref{eq:1}. We estimate Equation~\eqref{eq:2} by conditional Poisson regression, which conditions on each newcomer’s total number of subsequent PRs and thereby eliminates $\delta_{i}$; like PPML, it is consistent whenever the conditional mean is correctly specified, regardless of the distribution of the counts~\citep{wooldridge1999distribution}. The comparison relates a newcomer’s rate of subsequent PRs before and after their own exposures change; newcomers without any subsequent PR contribute nothing to it, so it uses the 48,641 newcomers with at least one.

\subsubsection{Inference and Interpretation}\label{sec:6-1-4}

Standard errors in both comparisons are clustered two-way, by developer and by repository~\citep{cameron2011robust}. Throughout this section, we report 95\% confidence intervals without adjustment for multiple comparisons. We apply the BH correction separately within each family of related estimates in a model, such as the estimates for responder types, the contrasts between responder types, and the agent interactions, and report corrected $p$-values, $p_{\mathrm{BH}}$; the families of each model are stated where it is introduced. We report an estimate only if the exposed group is large enough: main exposures require at least 500 exposed newcomers, of whom at least 100 opened a subsequent PR; agent-specific cells require 100 and 20; within-newcomer comparisons require 100 newcomers whose exposure changes during the 12~weeks. Given the sample size, we interpret associations by their magnitude, confidence intervals, and stability across specifications rather than by statistical significance alone. We describe non-significant estimates with wide confidence intervals as inconclusive.

\subsection{Subsequent PRs by Responder Type}\label{sec:6-2}

\subsubsection{Three Responder Types}\label{sec:6-2-1}

\begin{figure}[!htb]
  \centering
  \includegraphics[width=\linewidth,trim={0bp 4bp 0bp 5bp},clip]{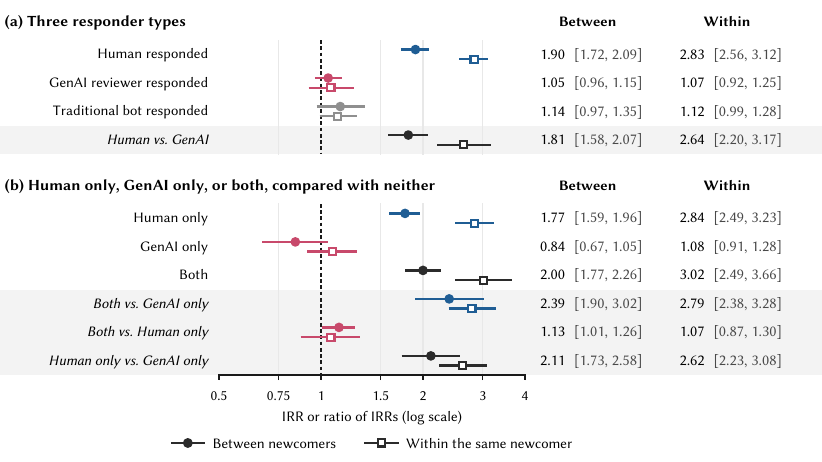}
  \caption{IRRs for subsequent PRs by responder type. (a) Each responder type, adjusting for the other two. (b) Combinations of human and GenAI responses, adjusting for traditional-bot responses. Shaded rows show ratios of IRRs.}
  \Description{Forest plots compare incidence rate ratios for three responder types and then combinations of human and GenAI responses, between and within newcomers.}
  \label{fig:followup-responder-type}
\end{figure}

We first enter three exposure indicators in Equations~\eqref{eq:1} and~\eqref{eq:2}. $H_{ik}$, $G_{ik}$, and $B_{ik}$ indicate whether a human, a GenAI reviewer, or a traditional bot, respectively, had responded to newcomer $i$ before interval $k$. For each responder type, we compare rates of subsequent PRs with and without a response from that type, holding the other two response indicators fixed. In each model, the three pairwise contrasts form one family for BH correction. Between newcomers, a human response was associated with a higher rate of subsequent PRs (IRR 1.90 [1.72,~2.09]), whereas neither a GenAI response (1.05 [0.96,~1.15]) nor a traditional-bot response (1.14 [0.97,~1.35]) was (Figure~\ref{fig:followup-responder-type}a). The IRR for human responses exceeded those for GenAI and traditional-bot responses by factors of 1.81 [1.58,~2.07] and 1.66 [1.41,~1.96], respectively (both $p_{\mathrm{BH}}<0.001$). GenAI and traditional-bot responses did not differ significantly (ratio 0.92 [0.75,~1.12]). A separate model fitted to both periods showed that the positive between-newcomer association for human responses was already present in the baseline period (IRR 1.54 [1.40,~1.70]; see the replication package). Within newcomers in the focal period, only human responses were associated with a higher rate of subsequent PRs. The ratio of the human to the GenAI IRR was 2.64 [2.20,~3.17].

\subsubsection{Interaction between Human and GenAI Responses}\label{sec:6-2-2}

The association between a GenAI response and subsequent PRs may depend on whether the newcomer has already received a human response. The model in Figure~\ref{fig:followup-responder-type}a does not distinguish these two cases, so we add an interaction term between human and GenAI responses:
\begin{equation}\label{eq:3}
  \beta^{\top} X_{ik} = \beta_{H} H_{ik} + \beta_{G} G_{ik} + \beta_{B} B_{ik} + \beta_{HG} H_{ik} G_{ik}.
\end{equation}
In Equation~\eqref{eq:3}, the reference category (\emph{neither}) comprises intervals in which neither a human nor a GenAI reviewer has responded. The terms $\exp(\beta_{H})$, $\exp(\beta_{G})$, and $\exp(\beta_{H} + \beta_{G} + \beta_{HG})$ give the IRRs for \emph{human only}, \emph{GenAI only}, and \emph{both}, respectively. Here, “only” means that the other responder type in this comparison has not yet responded. We control separately for traditional-bot responses through $B_{ik}$. The exponentiated interaction coefficient $\exp(\beta_{HG})$ gives the IRR for a human response when a GenAI reviewer has already responded divided by the corresponding IRR when no GenAI reviewer has yet responded. We focus on the human–GenAI interaction because both routinely comment on the change itself, whereas traditional bots mainly provide process and social support. All later analyses of responder types use Equation~\eqref{eq:3}. For BH correction, we group the interaction term with the three pairwise contrasts among the human-only, GenAI-only, and traditional-bot estimates. We report only confidence intervals for two contrasts, \emph{both} versus \emph{human only} and \emph{both} versus \emph{GenAI only}.

Between newcomers, with \emph{neither} as the reference, the IRR was 1.77 [1.59,~1.96] for \emph{human only}, 2.00 [1.77,~2.26] for \emph{both}, and 0.84 [0.67,~1.05] for \emph{GenAI only} (Figure~\ref{fig:followup-responder-type}b). Only the last estimate did not differ significantly from 1. The interaction term was 1.35 [1.04,~1.77] ($p_{\mathrm{BH}}=0.035$). The IRR for a human response was 2.39 when a GenAI reviewer had responded and 1.77 when none had. When a human had responded, the IRR for a GenAI response was 1.13 [1.01,~1.26], corresponding to a rate about 13\% higher. The human-only estimate exceeded the GenAI-only estimate by a factor of 2.11 [1.73,~2.58] ($p_{\mathrm{BH}}<0.001$).

Within newcomers, with \emph{neither} as the reference, the IRR was 2.84 [2.49,~3.23] for \emph{human only} and 1.08 [0.91,~1.28] for \emph{GenAI only}. The latter did not differ significantly from 1. The IRR for a human response did not differ significantly by whether a GenAI reviewer had responded (interaction term 0.99 [0.79,~1.23]).

\begin{findingbox}
\textbf{Finding 3.1:} Both between and within newcomers, human responses were associated with more subsequent PRs whether or not a GenAI reviewer had responded. When no human had responded, a GenAI response was not associated with more subsequent PRs.
\end{findingbox}

\subsection{Subsequent PRs by Support Type}\label{sec:6-3}

\subsubsection{From Responders to Support Types}\label{sec:6-3-1}

We next ask whether the same support was associated with different rates of subsequent PRs depending on its source. Using the codes of RQ2, we replace $H$, $G$, and $B$ with one indicator per responder type and support type, which switches on once that responder has provided that support. For each responder type, a separate indicator marks intervals in which a newcomer has received a response from that source but no technical, process, or social support from it so far. We do not interpret the estimates for this indicator. Each estimate thus compares having and not having received the indicated support from that responder type, holding the other indicators fixed, including the other support types from the same source. Within each support type, the pairwise contrasts between responder types form one family for BH correction.

\subsubsection{Technical Support}\label{sec:6-3-2}

\begin{figure}[!htb]
  \centering
  \includegraphics[width=\linewidth,trim={0bp 4bp 0bp 4bp},clip]{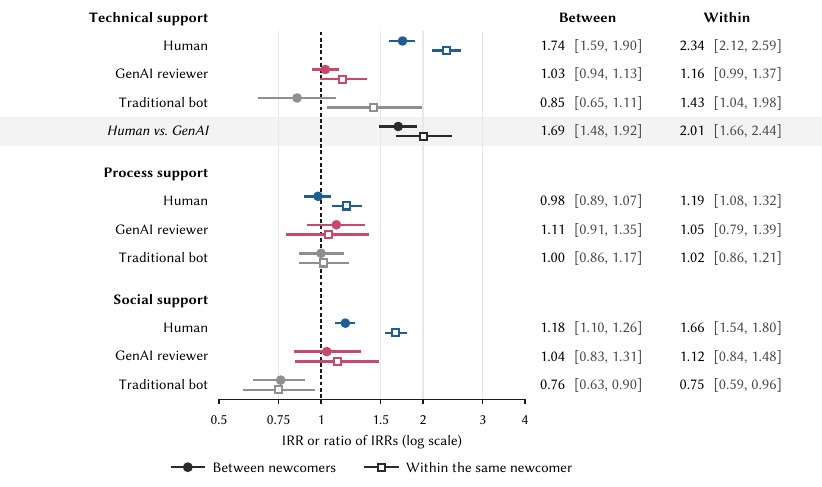}
  \caption{IRRs for subsequent PRs by support type and source. The shaded row shows the ratio of the IRR for human technical support to that for GenAI technical support.}
  \Description{Forest plot of technical, process and social support. The rate ratios for human technical support exceed those for GenAI technical support in both comparisons.}
  \label{fig:followup-support-type}
\end{figure}

Human technical support was associated with a higher rate of subsequent PRs (IRR 1.74 [1.59,~1.90]), whereas GenAI technical support was not (1.03 [0.94,~1.13]). The ratio of the two IRRs was 1.69 [1.48,~1.92] (Figure~\ref{fig:followup-support-type}). GenAI technical support did not differ significantly from that of traditional bots either (ratio 1.21 [0.91,~1.61], $p_{\mathrm{BH}}=0.19$). Within newcomers, the IRR was 2.34 [2.12,~2.59] for human technical support and 1.16 [0.99,~1.37] for GenAI technical support, a ratio of 2.01 [1.66,~2.44].

Technical support from traditional bots reached only 5.7\% of the newcomers they answered, and its estimates pointed in opposite directions between and within newcomers (0.85 [0.65,~1.11] and 1.43 [1.04,~1.98]), so we do not interpret them.

Appendix~\ref{app:c} reports the estimates with T1, T2, and T3 entered separately, between and within newcomers. The three types seldom arrived apart: of the newcomers who received T3 from a source, 96.1\% (human) and 99.3\% (GenAI) also received T1 or T2 from it. Our data therefore cannot attribute the difference between the two sources to any one type of technical support, and our conclusions rest on technical support as a whole.

\subsubsection{Process and Social Support}\label{sec:6-3-3}

Between newcomers, human process support was not associated with subsequent PRs (0.98 [0.89,~1.07]) and did not differ significantly from GenAI process support (ratio 0.88 [0.71,~1.09]) or traditional-bot process support (ratio 0.98 [0.81,~1.17]). Human social support was associated with a higher rate of subsequent PRs (IRR 1.18 [1.10,~1.26]). Its IRR exceeded that for traditional-bot social support (ratio 1.56 [1.30,~1.87]) but did not differ significantly from that for GenAI social support (ratio 1.13 [0.89,~1.45]). Estimates for social support from traditional bots pointed to fewer subsequent PRs across all four specifications (IRRs of 0.75--0.77; Table~\ref{tab:state-fixed}). For 84.6\% of the newcomers who received it, the first such response also gave process support, such as a request to sign a contributor license agreement before review. Our models use a single indicator for process support from traditional bots, which does not separate such requirements from routine guidance, so the association may partly reflect them.

\begin{findingbox}
\textbf{Finding 3.2:} Both between and within newcomers, human technical support was associated with more subsequent PRs. We found no such association for GenAI technical support, even though GenAI reviewers provided it to a larger share of the newcomers they answered than humans did. The two associations differed significantly.
\end{findingbox}

\subsection{Acceptance of the First PR}\label{sec:6-4}

\subsubsection{Merge Decisions Remained with People}\label{sec:6-4-1}

\begin{figure}[!htb]
  \centering
  \includegraphics[width=.91\linewidth,trim={43bp 3bp 0bp 4bp},clip]{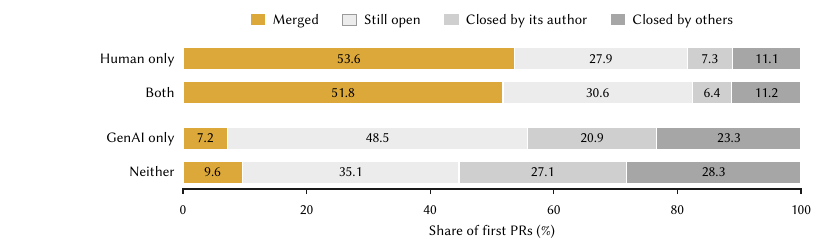}
  \caption{State of the first PR on day 31, by human and GenAI responses. Traditional-bot responses do not affect the grouping.}
  \Description{Stacked bars show that more than half of first PRs with a human response merged, compared with fewer than one in ten without one.}
  \label{fig:first-pr-state}
\end{figure}

First-PR acceptance was concentrated among newcomers who had received a human response. On GitHub, a PR is accepted when someone with write access merges it, adding its commits to the repository. Reviews are a separate action: a reviewer submits a review as an approval, a request for changes, or a comment, and an approval does not itself merge the PR. In the focal period, no GenAI reviewer performed a merge for which GitHub identified the merging account. Of the first PRs merged within the 31-day response window, 91.3\% had received a human response. GenAI reviewers approved 0.2\% of first PRs and requested changes on 0.1\%, against 35.2\% and 10.3\% for humans. This matches the tools’ design during the period we study. The most widely deployed GenAI reviewer was GitHub Copilot’s pull-request reviewer, which submitted comment reviews only; these did not count toward required approvals~\citep{githubdocs_codereview,github2026approve}. By day 31, the merge rates for first PRs were 53.6\% for \emph{human only}, 51.8\% for \emph{both}, 9.6\% for \emph{neither}, and 7.2\% for \emph{GenAI only} (Figure~\ref{fig:first-pr-state}). Almost half of first PRs with a GenAI response but no human response (48.5\%) were still open at day 31.

\subsubsection{Holding the State Fixed}\label{sec:6-4-2}

PR acceptance has been linked to subsequent contributions~\citep{legay2018impact}, and in our sample almost all accepted first PRs received a human response. A comparison of human and GenAI responses can therefore reflect acceptance as well as the responses themselves, and the estimates for human responses may partly stem from the influence of acceptance. To account for this, we add the first PR’s state (divided into open, merged, closed by its author, and closed by others) to Equations~\eqref{eq:1} and~\eqref{eq:2}, using the exposures of Sections~\ref{sec:6-2} and~\ref{sec:6-3}. The state enters as a time-varying covariate, lagged by one day and frozen at the end of the 31-day response window like the exposures. Between newcomers, this specification compares newcomers whose first PRs were in the same state; within newcomers, it compares a newcomer’s rate of subsequent PRs before and after an exposure while the first PR is in the same state.

Table~\ref{tab:state-fixed} shows the results. Newcomers whose first PR had been merged opened subsequent PRs at a higher rate than those whose first PR was still open (IRR 2.76 [2.51,~3.04]). Within newcomers, the rate was also higher after the merge than before it (IRR 1.65 [1.55,~1.75]). The pattern differed for first PRs closed by others. Between newcomers, those whose first PR was closed by someone else opened no more subsequent PRs than those whose first PR remained open (0.91 [0.78,~1.05]). Within newcomers, the rate was lower after someone else closed the first PR than while it was open (0.42 [0.34,~0.52]). Compared with first PRs that remained open, those closed by their own authors were associated with more subsequent PRs between newcomers (1.87 [1.67,~2.10]) but fewer within newcomers (0.51 [0.45,~0.58]); the latter largely disappeared when possibly repeated PRs were excluded (Section~\ref{sec:6-6-1}). Acceptance was thus closely associated with subsequent PRs, and part of the associations for human responses may reflect acceptance rather than the responses~themselves.

\input{tables/table4}

However, holding the state fixed did not uniformly weaken the associations between human responses and subsequent PRs. The human-only estimate fell from 1.77 to 1.27 [1.13,~1.42] between newcomers, and human social support from 1.18 to 0.93 [0.87,~0.99]. Human technical support changed little, from 1.74 to 1.59 [1.47,~1.71] between newcomers. Within newcomers, holding the first PR’s state fixed and using \emph{neither} as the reference, the IRR was 1.81 [1.62,~2.03] for \emph{human only} and 1.00 [0.86,~1.16] for \emph{GenAI only}. In the support-type model, the IRR was 1.89 [1.73,~2.06] for human technical support and 1.10 [0.95,~1.27] for GenAI technical support. Neither a GenAI response alone nor GenAI technical support was associated with a significant change in the rate of subsequent PRs. The IRR for human technical support exceeded that for GenAI technical support by a factor of 1.48 [1.31,~1.66] between newcomers in the same state and 1.71 [1.45,~2.03] within~newcomers.

\subsubsection{Late Acceptance}\label{sec:6-4-3}

When the state is held fixed, it freezes with the response window at day 31, so a first PR merged later but before the end of the 12~weeks still counts as open, and the effect of such late merges cannot be ruled out. In our data, among first PRs still open at day 31, late merges were indeed more common after human technical support (18.1\% vs.~9.2\%) but not after GenAI technical support (13.1\% vs.~13.0\%). We therefore re-estimated the four state-fixed models of Table~\ref{tab:state-fixed} with the first PR’s state updated through day 83 while the response exposures stayed frozen at day 31. The association of acceptance grew within newcomers, from 1.65 to 1.80, whereas the response estimates barely moved: the human-only estimate went from 1.27 to 1.25 between newcomers and stayed at 1.81 within newcomers, and human technical support went from 1.59 to 1.57 between newcomers and stayed at 1.89 within newcomers. Human technical support still exceeded GenAI technical support, by a factor of 1.46 [1.30,~1.64] between newcomers and 1.70 [1.43,~2.01] within~newcomers. Late merges after day 31 therefore do not explain the association between human technical support and subsequent PRs.

\begin{findingbox}
\textbf{Finding 3.3:} More than nine in ten accepted first PRs had received a human response, and acceptance was closely associated with subsequent PRs, but acceptance alone does not explain the associations of human responses. With the first PR’s state held fixed, human responses and human technical support were still associated with more subsequent PRs both between and within newcomers, and this held when merges after day 31 were taken into account.
\end{findingbox}

\subsection{Agent-assisted Newcomers}\label{sec:6-5}

Among the 137,014 newcomers whose agent status could be determined (Section~\ref{sec:3-2-4}), we interact the exposures for responder types and for support types with agent-assisted status, estimating the interactions separately between and within newcomers, without holding the first PR’s state fixed. For each of the two sets of exposures, a joint Wald test asks whether agent-assisted newcomers differ from others in any of the associations. Within each model, all interactions with agent-assisted status form one family for BH correction. These interactions describe whether the associations differ for newcomers whose first PR carried traces of a coding agent, not the effect of using~an~agent.

\subsubsection{Responder Types}\label{sec:6-5-1}

Agent-assisted newcomers were less likely to receive a human response (Section~\ref{sec:4-4}), and their first PRs were 8.5~pp [7.1,~9.9] less likely to be merged within 31~days than those of other newcomers in the same repository and quarter. They nevertheless opened more subsequent PRs on average (1.82 vs.~1.32), with a larger share in the first week (36.3\% vs.~29.5\%). Among agent-assisted newcomers, a human response alone was associated with more subsequent PRs both between newcomers (IRR 1.83 [1.34,~2.52]) and within newcomers (IRR 2.02 [1.49,~2.75]). Between newcomers, the responder-type interactions were not jointly significant ($p=0.26$). For a human response alone, the ratio of IRRs was 1.03 [0.76,~1.41] (first row of Figure~\ref{fig:agent-assisted}). Within newcomers, the joint test was significant ($p<0.001$), but none of the three interactions was individually significant after correction. The smallest ratio was for a human response alone (0.70 [0.52,~0.94], $p_{\mathrm{BH}}=0.060$). Given the association between acceptance and subsequent PRs, this smaller increase may partly reflect the lower merge rate and the greater concentration of subsequent PRs in the first week among agent-assisted newcomers.

\subsubsection{Support Types}\label{sec:6-5-2}

\begin{figure}[!htb]
  \centering
  \includegraphics[width=.975\linewidth,trim={22bp 4bp 0bp 4bp},clip]{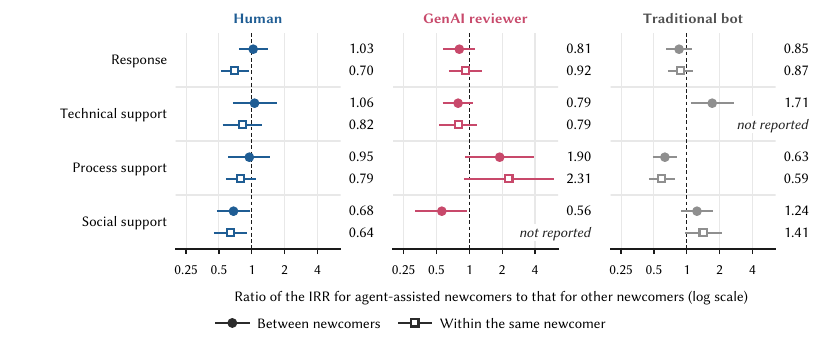}
  \caption{Ratios of IRRs for subsequent PRs for agent-assisted newcomers to those for other newcomers. We exclude newcomers with undetermined agent status and do not hold the first PR’s state fixed. The label “not reported” indicates that fewer than 100 agent-assisted newcomers changed exposure status. Appendix~\ref{app:d} reports the group estimates.}
  \Description{Three panels compare agent-assisted with other newcomers across response and support types. Two within-newcomer estimates for traditional bots and GenAI reviewers are not reported.}
  \label{fig:agent-assisted}
\end{figure}

Human technical support was also associated with more subsequent PRs among agent-assisted newcomers (IRR 1.85 [1.17,~2.93] between newcomers and 1.93 [1.29,~2.89] within newcomers). We then asked whether any of the support-type associations differed between agent-assisted and other newcomers. Joint tests indicated that at least one did, both between and within newcomers (both $p<0.001$). After correction, the only such difference concerned process support from traditional bots, which was associated with fewer subsequent PRs only among agent-assisted newcomers (Figure~\ref{fig:agent-assisted}). For human technical support, the evidence on a group difference was inconclusive.

\begin{findingbox}
\textbf{Finding 3.4:} Among agent-assisted newcomers, both human responses and human technical support were associated with more subsequent PRs. Whether these associations were stronger or weaker than for other newcomers remains unclear. The clearest group difference concerned process support from traditional bots, which was associated with fewer subsequent PRs only among agent-assisted newcomers.
\end{findingbox}

\subsection{Robustness}\label{sec:6-6}

Each check in this section addresses one alternative explanation.

\subsubsection{Possibly Repeated PRs}\label{sec:6-6-1}

\begin{figure}[!t]
  \centering
  \includegraphics[width=.985\linewidth,trim={9bp 0bp 0bp 3bp},clip]{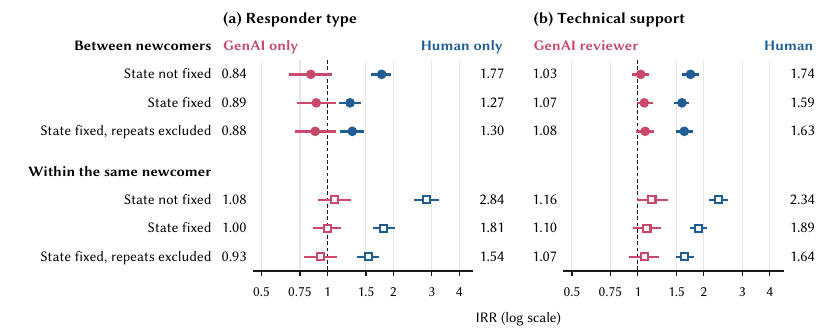}
  \caption{Core estimates across robustness checks. (a) Responder type. (b) Technical support. State refers to the state of the first PR and repeats to possibly repeated PRs. The replication package gives the confidence limits for each specification.}
  \Description{Across specifications, estimates for human responses and human technical support remain above one. The GenAI estimates stay near one.}
  \label{fig:specifications}
\end{figure}

Some subsequent PRs are produced by the responses themselves, such as resubmissions after review. We therefore excluded the PRs flagged as possible resubmissions or backports (Section~\ref{sec:3-2-3}) and re-estimated the four state-fixed models of Table~\ref{tab:state-fixed}. Between newcomers, the exclusion did not weaken the associations: the human-only estimate was 1.30 [1.14,~1.47] and human technical support 1.63 [1.50,~1.78], against 1.27 and 1.59 with all subsequent PRs. Within newcomers, the estimates fell: the human-only estimate from 1.81 to 1.54 [1.37,~1.72], and human technical support from 1.89 to 1.64 [1.50,~1.80]. The within-newcomer sample also shrank from 48,616 to 37,354 newcomers, because newcomers whose subsequent PRs were all flagged no longer contribute to this comparison. In both comparisons, the GenAI-only estimate remained close to 1 (Figure~\ref{fig:specifications}). The IRR for human technical support still exceeded that for GenAI technical support by a factor of 1.51 [1.33,~1.72] between newcomers and 1.54 [1.28,~1.86] within newcomers (both $p_{\mathrm{BH}}<0.001$).

Within newcomers, excluding possible repeats had the largest impact on two estimates, measured relative to their size on the log scale. Both concern situations in which we would expect repeated PRs. The negative association for first PRs closed by their own authors largely disappeared, with the IRR rising from 0.51 to 0.92 [0.82,~1.03], consistent with a new PR being opened before the old one was closed. The IRR for human process support, which includes requests to resubmit a PR or retarget it to another branch, fell from 1.11 to 1.05 [0.94,~1.16]. Its excess over 1 thus fell by more than half. By comparison, the associations of the other human responses shrank less, and the estimates for merged PRs (1.65 to 1.73) and for PRs closed by others (0.42 to 0.45) changed little. Because the flags are deliberately broad, the excluded PRs also include some new contributions. Part of the within-newcomer association of human responses thus overlaps with possibly repeated PRs, but the difference between human and GenAI technical support remains robust.

\subsubsection{Daily Time Bands}\label{sec:6-6-2}

For the between-newcomer comparison, we refit the human–GenAI interaction model and the support-type model with one time band per day over all 12~weeks (84 bands instead of 24). Across both models, each IRR and confidence limit changed by less than 0.05\% relative to its original value.

\subsubsection{Unmeasured Confounding}\label{sec:6-6-3}

Following recommendations for empirical software engineering~\citep{furia2026mitigating}, we report E-values to assess the sensitivity of the observed associations to unmeasured confounding. The E-value is the minimum strength of association, on the rate-ratio scale, that an unmeasured confounder would need to have with both the exposure and the rate of subsequent PRs, conditional on the covariates and fixed effects, to explain away the observed association. The E-value for the confidence interval gives the corresponding strength needed for the 95\% confidence interval to include 1. In the between-newcomer models holding the first PR’s state fixed, the E-values were 1.85 for a human response alone and 2.55 for human technical support. The corresponding E-values for the 95\% confidence intervals were 1.52 and 2.30.

\subsubsection{Across Specifications}\label{sec:6-6-4}

Figure~\ref{fig:specifications} summarizes the core estimates of both comparisons before and after the two adjustments with the largest influence: holding the first PR’s state fixed and, in addition, excluding possibly repeated PRs. The late-acceptance check and daily time bands barely changed these estimates. In every specification, a human response alone and human technical support were associated with higher rates of subsequent PRs, with IRRs from 1.27 to 2.84, whereas the IRRs for a GenAI response alone and GenAI technical support ranged from 0.84 to 1.16, none of them significant.

The two other kinds of human support varied across specifications. Within newcomers, the state-fixed IRR for human process support fell from 1.11 to 1.05 after possibly repeated PRs were excluded. Requests to resubmit a PR or retarget it to another branch may themselves lead to new PRs. We therefore do not interpret this association substantively. Human social support was highly sensitive to the specification: between newcomers, it fell from 1.18 to 0.93, slightly below 1, once the first PR’s state was held fixed; within newcomers, it fell from 1.66 to 1.20 with the state fixed and was 1.15 when possibly repeated PRs were also excluded. Its association largely overlapped with acceptance and was weaker than that of human technical support in every specification.

\par\addvspace{4pt}\noindent
{\interlinepenalty=10000 \rqanswer{3} Both between and within newcomers, human responses were associated with more subsequent PRs. When no human had responded, GenAI responses showed no such association. Human technical support was also associated with more subsequent PRs, whereas GenAI technical support was not. The difference between the two associations was significant in both comparisons, even with the first PR’s state held fixed and possible repeats excluded. These human associations also held for agent-assisted newcomers. However, we could not determine whether either association was stronger or weaker for agent-assisted newcomers than for other newcomers.\par}

%% file: tables/table4.tex
\newcommand{\ci}[1]{{\footnotesize\color{black!65}[#1]}}   
\definecolor{posbg}{HTML}{CCE8F7} 
\definecolor{negbg}{HTML}{F9D3D3} 
\begin{table}[!htbp]
\caption{IRRs for subsequent PRs without and with the first PR's state held fixed. The rows for the first PR's state come from the support-type models. Blue and red shading indicate 95\% CIs entirely above and below~1,~respectively.}
\label{tab:state-fixed}
\centering\small
\begin{threeparttable}
\setlength{\tabcolsep}{2.8pt}
\renewcommand{\arraystretch}{1.07}
\begin{tabular}{@{}p{\dimexpr.260\linewidth-\tabcolsep\relax}%
  *{4}{>{\centering\arraybackslash}p{\dimexpr.185\linewidth-2\tabcolsep\relax}}}
\toprule
 & \multicolumn{2}{c}{\textbf{Between newcomers}} & \multicolumn{2}{c}{\textbf{Within the same newcomer}} \\
\cmidrule(lr){2-3}\cmidrule(l){4-5}
\textbf{Exposure or state} & \textbf{State not fixed} & \textbf{State fixed} & \textbf{State not fixed} & \textbf{State fixed} \\
\midrule
\multicolumn{5}{@{}l}{\textit{Responder types}} \\
\quad Human only & \cellcolor{posbg}1.77 \ci{1.59,~1.96} & \cellcolor{posbg}1.27 \ci{1.13,~1.42} & \cellcolor{posbg}2.84 \ci{2.49,~3.23} & \cellcolor{posbg}1.81 \ci{1.62,~2.03} \\
\quad GenAI only & 0.84 \ci{0.67,~1.05} & 0.89 \ci{0.73,~1.09} & 1.08 \ci{0.91,~1.28} & 1.00 \ci{0.86,~1.16} \\
\quad Both & \cellcolor{posbg}2.00 \ci{1.77,~2.26} & \cellcolor{posbg}1.44 \ci{1.26,~1.63} & \cellcolor{posbg}3.02 \ci{2.49,~3.66} & \cellcolor{posbg}1.81 \ci{1.54,~2.12} \\
\addlinespace[3pt]
\multicolumn{5}{@{}l}{\textit{Support types}} \\
\quad Human technical & \cellcolor{posbg}1.74 \ci{1.59,~1.90} & \cellcolor{posbg}1.59 \ci{1.47,~1.71} & \cellcolor{posbg}2.34 \ci{2.12,~2.59} & \cellcolor{posbg}1.89 \ci{1.73,~2.06} \\
\quad GenAI technical & 1.03 \ci{0.94,~1.13} & 1.07 \ci{0.99,~1.17} & 1.16 \ci{0.99,~1.37} & 1.10 \ci{0.95,~1.27} \\
\quad Traditional bot technical & 0.85 \ci{0.65,~1.11} & 0.89 \ci{0.68,~1.15} & \cellcolor{posbg}1.43 \ci{1.04,~1.98} & \cellcolor{posbg}1.38 \ci{1.02,~1.87} \\
\addlinespace[2pt]
\quad Human process & 0.98 \ci{0.89,~1.07} & 0.95 \ci{0.87,~1.04} & \cellcolor{posbg}1.19 \ci{1.08,~1.32} & \cellcolor{posbg}1.11 \ci{1.01,~1.22} \\
\quad GenAI process & 1.11 \ci{0.91,~1.35} & 1.12 \ci{0.92,~1.35} & 1.05 \ci{0.79,~1.39} & 1.09 \ci{0.81,~1.47} \\
\quad Traditional bot process & 1.00 \ci{0.86,~1.17} & 1.05 \ci{0.90,~1.23} & 1.02 \ci{0.86,~1.21} & 1.10 \ci{0.90,~1.35} \\
\addlinespace[2pt]
\quad Human social & \cellcolor{posbg}1.18 \ci{1.10,~1.26} & \cellcolor{negbg}0.93 \ci{0.87,~0.99} & \cellcolor{posbg}1.66 \ci{1.54,~1.80} & \cellcolor{posbg}1.20 \ci{1.11,~1.29} \\
\quad GenAI social & 1.04 \ci{0.83,~1.31} & 1.02 \ci{0.82,~1.28} & 1.12 \ci{0.84,~1.48} & 1.00 \ci{0.77,~1.30} \\
\quad Traditional bot social & \cellcolor{negbg}0.76 \ci{0.63,~0.90} & \cellcolor{negbg}0.77 \ci{0.65,~0.91} & \cellcolor{negbg}0.75 \ci{0.59,~0.96} & \cellcolor{negbg}0.75 \ci{0.58,~0.98} \\
\addlinespace[3pt]
\multicolumn{5}{@{}l}{\textit{First PR's state (vs. open)}} \\
\quad Merged & \textemdash & \cellcolor{posbg}2.76 \ci{2.51,~3.04} & \textemdash & \cellcolor{posbg}1.65 \ci{1.55,~1.75} \\
\quad Closed by its author & \textemdash & \cellcolor{posbg}1.87 \ci{1.67,~2.10} & \textemdash & \cellcolor{negbg}0.51 \ci{0.45,~0.58} \\
\quad Closed by others & \textemdash & 0.91 \ci{0.78,~1.05} & \textemdash & \cellcolor{negbg}0.42 \ci{0.34,~0.52} \\
\midrule
Newcomers in fit & 148,630 & 148,562 & 48,641 & 48,616 \\
Estimator & \multicolumn{2}{c}{PPML (Equation~\eqref{eq:1})} & \multicolumn{2}{c}{Conditional Poisson (Equation~\eqref{eq:2})} \\
Fixed effects & \multicolumn{2}{c}{Repository, quarter, time band} & \multicolumn{2}{c}{Newcomer, time band} \\
\bottomrule
\end{tabular}
\end{threeparttable}
\end{table}

%% file: sections/07-discussion.tex
\section{Discussion}\label{sec:7}

\subsection{Responsiveness Measures When GenAI Reviewers Respond}\label{sec:7-1}

That automated responses distort responsiveness measures is not new. Bots frequently give the first response to a PR~\citep{hasan2023understanding}, and the CHAOSS definition of time to first response recommends leaving out automated responses when the metric is meant to reflect community engagement~\citep{chaoss2024time}. What GenAI reviewers change is what an automated response contains. Traditional bots are easy to set aside, because what they post, such as build results, license checks, labels, and greetings, rarely passes for code review. GenAI reviewers are automated as well, but their comments address the change itself, and in our data they gave technical support to a larger share of the newcomers they answered than humans did. Judging by their content, it may seem reasonable to count GenAI responses alongside human responses. Doing so, however, would conceal the decline in human reach: in the baseline period, the share of newcomers who received a human or GenAI response within a day differed from the share who received a human response within a day by only 0.5~pp (52.0\% vs.~51.5\%); in the focal period, the gap widened to 11.5~pp (52.5\% vs.~41.0\%). Counts of human activity would not have shown the change either: the number of people who answered newcomers and the number of human responses both rose slightly, while the share of newcomers answered by a human fell. Only newcomer-level measures that distinguished responder types captured the change.

This distinction matters because human responses were associated with more subsequent contributions, whereas we found no such association for GenAI responses when no human had responded. A newcomer can receive substantive feedback from a GenAI reviewer and still be waiting for a human response. Among first PRs with a GenAI response but no human response over the entire response window, almost half (48.5\%) were still open at day 31. Together, these findings illustrate the responsiveness illusion.

\subsection{Human Responses Did Not Keep Pace}\label{sec:7-2}

The number of newcomers grew by 26.0\%, while the number who received a human response grew by only 8.2\%. The number of people answering newcomers rose only slightly, and each answered about as many newcomers as before. Human responses per newcomer fell from 2.63 to 2.15. Among newcomers who received a human response, the share who received technical support from a human changed little. The decline in human technical support across all newcomers therefore largely reflected the drop in human reach. Meanwhile, technical support increasingly came from automated responders alone. By the second quarter of 2026, nearly one-third of newcomers who received technical support received it only from automated responders.

Within the same repositories, the share who received a human response fell 2.5~pp more for newcomers without any prior public PRs than for others (Section~\ref{sec:4-4}). When reviewers have less time, newcomers with little prior experience may be particularly likely to go unanswered. Social support followed a different pattern. Even among newcomers who received a human response, the share who received human social support fell by 3.5~pp within repositories. GenAI reviewers provided social support to only 5.6\% of the newcomers they answered. Although social support was not robustly associated with short-term subsequent contributions once the first PR’s state was held fixed (Section~\ref{sec:6-6-4}), its decline may still reflect thinner interpersonal contact under heavy load.

One possible explanation for these patterns is that maintainers facing rising demand ration their most effortful attention~\citep{yang2026ban,rahman2026pays,robles2026stewardship}, while GenAI reviewers fill the most visible gap, technical comments. The two may reinforce each other: after repositories adopted GitHub Copilot’s reviewer, maintainers received more PRs and faced a heavier review load~\citep{xu2026reviewer}. In our data, the decline in human reach was concentrated in repositories with GenAI responses, where newcomer numbers also grew faster (Section~\ref{sec:4-3-2}). Our data are consistent with this explanation but cannot establish it. Whatever the causal direction, the human responses associated with subsequent contributions still depend on maintainers’ time and reach a shrinking share of newcomers.

\subsection{Human versus GenAI Technical Support}\label{sec:7-3}

The shift toward automated technical support raises the question of whether the source of support matters for subsequent contributions. GenAI reviewers provided technical support to a larger share of the newcomers they answered than humans did. Yet human technical support was associated with more subsequent PRs, whereas we found no such association for GenAI technical support. In the within-newcomer comparison with the first PR’s state held fixed, the ratio of IRRs was 1.71 [1.45,~2.03] for human versus GenAI technical support. The difference persisted when we accounted for later merges and when we excluded possible repeats (Sections~\ref{sec:6-4-3} and~\ref{sec:6-6-1}). Still, our design cannot rule out time-varying selection. For example, maintainers may start responding once a newcomer becomes more active.

One possible explanation lies in the project knowledge that human reviewers can share. Reviewers familiar with the project may share knowledge that is absent from repository files, such as the project’s history, the reasons behind its conventions, or its future directions. Studies of socialization describe how newcomers learn a community’s practices by interacting with its members~\citep{ducheneaut2005socialization,steinmacher2021mentor}, and studies of open source code review show that human reviewers also give feedback on understanding, testing, and knowledge transfer~\citep{zhong2026synergy}. This context may help newcomers identify what they could contribute next. GenAI reviewers also shared broader knowledge (T3). They did so for a larger share of the newcomers they answered than humans did. Most T3 responses from both sources in our sample conveyed repository-specific knowledge. Of the 50 responses sampled from each source, eight human responses and three GenAI responses addressed the project’s history, design rationale, or future directions (Section~\ref{sec:5-2-2}).

Human feedback may also shape newcomers’ expectations of acceptance. Holding the first PR’s state fixed accounts for merges that have already occurred, but cannot capture these expectations. When someone with merge authority suggests specific changes, a newcomer may expect the PR to be accepted after revision. A human response may itself signal that a maintainer is willing to spend time on the contribution.

The difference may also stem from GenAI feedback and its deployment. GenAI reviewers may produce false positives or misinterpret deliberate design choices~\citep{lin2026coderabbit,cynthia2026responses}. Projects may also enable GenAI reviewers on PRs where human attention is scarce, a form of targeting within repositories that repository fixed effects do not remove. GenAI feedback may still help newcomers improve their first PRs. Our analysis tracks subsequent PRs in the same repository and does not measure what newcomers learned from the feedback.

\subsection{GenAI on Both Sides of the First PR}\label{sec:7-4}

Agent-assisted newcomers show where automation on the contribution side meets scarce human attention on the review side. Within the same repository and quarter, they were 7.7~pp less likely to be answered by a human and 8.5~pp less likely to have their first PR merged within 31~days, with no significant difference in receiving a GenAI response. Descriptively, however, they opened more subsequent PRs, 1.82 on average against 1.32 for other newcomers (Section~\ref{sec:6-5-1}).

Among newcomers who received a human response, agent-assisted newcomers were not significantly less likely than others to receive any type of human support and were slightly more likely to receive technical support. One possible explanation is that coding agents enable newcomers who might otherwise make only small changes to attempt more extensive ones. Comparing PRs submitted by the same authors to the same repositories, Watanabe et~al.~\citep{watanabe2026use} found that agent-assisted PRs more often served multiple purposes. At submission, the median number of lines added was twice as high for agent-assisted PRs as for human-authored PRs. Beyond bug fixes, revisions included adapting generated code to project conventions and architectural requirements. Even functionally correct code may therefore still call for technical guidance from project members. In our study, human technical support remained associated with more subsequent contributions among agent-assisted newcomers (Section~\ref{sec:6-5-2}). This suggests that human technical support may still matter for newcomers’ continued participation even when they use coding agents.

After correction, only the association between process support from traditional bots and subsequent contributions differed significantly between the two groups. This support was associated with fewer subsequent PRs only among agent-assisted newcomers. Agent users may be less willing to complete manual steps such as signing license agreements or filling in templates, or some repositories may use bots to post policy notices aimed at AI-generated PRs~\citep{yang2026ban,hora2026permit}; because we did not systematically analyze the texts of these bot responses, we cannot distinguish between the two.

\subsection{Comparison with Prior Work}\label{sec:7-5}

Prior studies have established parts of this picture. We connect them at the newcomer level: who responded to a first PR, what each response provided, and what the newcomer did next.

\textbf{First responses.} Hasan et~al.~\citep{hasan2023understanding} separated human from bot first responses and found that, among newcomers who received a human response, those whose first human response came within a day were more likely to contribute again. We extend the comparison: when no human had responded, a GenAI response was not associated with more subsequent contributions.

\textbf{Automated review.} Wessel et~al.~\citep{wessel2022gatekeepers} found that adopting code review bots was followed by less communication between contributors and maintainers. We also saw less human communication with newcomers, primarily in reach. Newcomers whom a human answered received nearly as many human responses as before, while a smaller share of newcomers heard from a human at all. Chowdhury et~al.~\citep{chowdhury2026industry} found that agent-authored PRs reviewed only by code review agents were merged less often than those reviewed only by humans. We observed a similar pattern for newcomers’ first PRs. By day 31, those with a GenAI response but no human response had the lowest merge rate (Section~\ref{sec:6-4-1}).

\textbf{AI-authored contributions.} Duma et~al.~\citep{duma2026reviews} found that many AI-authored PRs receive no review and that the reviews they do receive come mainly from AI agents. Our agent-assisted newcomers, who were people rather than agent accounts, likewise heard less often from a human and more often from a GenAI reviewer, but the latter gap was no longer significant within the same repository and quarter. In Rahman et~al.'s~\citep{rahman2026pays} survey, reviewers reported deferring or rerouting newcomers' AI-authored PRs when it was unclear whether the newcomers took responsibility for the changes and reviewed them. Of the open-ended answers about communication, 27.7\% described exchanges becoming more transactional, with less mentoring. The lower human reach among agent-assisted newcomers is consistent with the first finding. As for the second, once a human responded, agent-assisted newcomers were more likely than others to receive process support from a human (Section~\ref{sec:5-5}), which is consistent with more transactional exchanges, such as requests to disclose AI use and verify AI-generated changes. Whether mentoring decreased is harder to assess, because our codes record whether support was provided, not its intensity.

\subsection{Implications}\label{sec:7-6}

\textbf{For maintainers.} To identify gaps in human attention, projects should track human responses separately from overall responsiveness. Useful measures include the share of first PRs answered by a human, the time to the first human response, and the share of first PRs still open after a month. Because human technical support was more strongly associated with subsequent contributions than GenAI technical support, projects that aim to encourage such contributions should also decide which first PRs still need human attention after an automated review.

\textbf{For tool builders.} GenAI reviewers can recognize first-time contributors, whom GitHub already labels, and flag their PRs without adding to maintainers’ notifications. For example, a tool could mark such PRs as awaiting human review and list those answered only by automated responders separately in the review queue, so that maintainers can triage them at their own pace. Tools should also avoid wording that reads as the project’s decision, such as declaring a PR safe to merge when the tool cannot merge it.

\textbf{For platforms.} Repository insights and community-health dashboards should separate human from automated responses and count GenAI reviewers as automated responders even when their comments read like review. Showing newcomers whether a project member has seen their PR would make the difference visible to those it affects. Platforms have also begun to let GenAI reviews count as approvals: since September 2026, a repository can allow approving reviews by GitHub Copilot’s reviewer to satisfy its required-approval rule~\citep{github2026approve,github2026merge}. Our data predate this change and cannot show its consequences. They do indicate what to monitor: whether first-time contributors whose PRs are approved by a GenAI reviewer also receive a response from a person.

\textbf{For researchers.} Studies of project responsiveness should distinguish responses from humans, traditional bots, and GenAI reviewers. As humans and GenAI reviewers increasingly review the same PRs, future research could examine which review tasks GenAI can take on and which suggestions require additional work from human reviewers to verify or correct.

\subsection{Future Work}\label{sec:7-7}

First, we examined the association between GenAI responses and newcomers’ subsequent contributions. A newcomer’s activity and the nature of their changes may affect both whether they receive a GenAI response and whether they contribute again. This makes it difficult to identify the causal effect of GenAI review on subsequent contributions. Future studies could work with open source projects to randomly assign eligible first PRs to GenAI review and examine how this affects subsequent contributions. Where repositories let GenAI reviews count as approvals~\citep{github2026approve}, studies could also ask whether first PRs accepted on a GenAI approval are likewise followed by more contributions, and whether the difference in technical support remains. Second, surveys and interviews could ask newcomers how they interpret GenAI reviews and whether they can distinguish them from human reviews. Interviews could help distinguish the explanations for the stronger association of human technical support. Researchers could ask whether human responses taught newcomers something undocumented about the project, led them to expect their PR to be accepted, or signaled that a maintainer was willing to invest time in their contribution. Third, future work could compare the technical accuracy of human and GenAI feedback by examining review comments alongside the corresponding code changes and their intended behavior.

%% file: sections/08-threats-to-validity.tex
\section{Threats to Validity}\label{sec:8}

\subsection{Construct Validity}\label{sec:8-1}

\textbf{Responder attribution.} We classified responders by account rather than by message text. Consequently, LLM-generated comments posted through personal accounts count as human responses. However, reclassifying such comments as GenAI responses could widen rather than diminish the observed differences in response content between humans and GenAI reviewers.

\textbf{Content coding.} Assigning support categories to free-text review comments involves some subjectivity, as reflected in the agreement between human annotators. Automated coding introduces additional classification noise, although the automated labels agreed closely with the adjudicated labels in our validation sample (\mbox{$F_1 = 0.75$--$0.89$}, Table~\ref{tab:validation}).

\textbf{Agent detection.} Coding-agent use that leaves no explicit trace in repository records cannot be observed, so our measure underestimates overall agent use. However, because maintainers likewise cannot directly observe such use in the PR when deciding how to respond, our comparisons focus on a distinction relevant to the review process, namely whether a first PR carries visible traces of agent assistance. PRs opened directly by bot accounts are outside our scope by design.

\textbf{Subsequent contributions and response window.} Subsequent PRs measure short-term contribution activity over 12~weeks and cannot establish whether newcomers stay with the project in the long term. We likewise restrict responses to those posted before closure and within 31~days of PR creation. Although this excludes later feedback, the 31-day window captured 90.7\% and 89.5\% of all pre-closure responses over 12~weeks in the baseline and focal periods, respectively (Section~\ref{sec:3-1}).

\subsection{Internal Validity}\label{sec:8-2}

\textbf{Unmeasured confounding and selection.} Newcomers who receive human responses may differ from others in unobserved ways, such as PR quality or prior ties to maintainers. To address this concern, we use within-newcomer models to absorb individual and PR-level differences fixed at submission and report E-values to assess the sensitivity of our main between-newcomer estimates to unmeasured confounding. Nevertheless, our observational design cannot fully rule out time-varying confounding, such as concurrent shifts in newcomer engagement and maintainer attention, or selective deployment of GenAI review within repositories.

\textbf{Controlling for the first PR’s state.} Holding the first PR’s state fixed adjusts for an outcome that responses themselves may influence, which can introduce bias if unobserved factors affect both PR decisions and subsequent contributions. Within-newcomer models absorb time-invariant PR characteristics, and we report estimates both with and without this adjustment so that our main conclusions do not rest on a single model specification.

\textbf{Period comparisons.} Our models for the period comparisons in RQ1 and RQ2 account for stable differences across repositories. Alongside the spread of GenAI review, concurrent changes in platform features, contributor composition, and broader labor-market conditions may also explain some of the observed differences.

\subsection{External Validity}\label{sec:8-3}

Our sample consists of GitHub repositories with at least 1,000~stars and sustained activity, so our findings may not generalize directly to smaller, younger, or less active projects or to other hosting platforms. The focal period spans January 2025 to July 2026, when coding agents and GenAI review tools spread rapidly and continued to evolve. As newer generations of these tools emerge and their workflows evolve, both maintainer responses and newcomers’ subsequent contribution patterns may change in the years ahead.

%% file: sections/09-conclusion.tex
\section{Conclusion}\label{sec:9}

As generative AI tools reshape pull-based development, we examined who answered newcomers’ first PRs, what support newcomers received, and how these responses related to their subsequent contributions. We studied the first PRs of 266,584~newcomers across 718~GitHub repositories. Comparing 2023--2024 with 2025--2026, we found that the overall response rate held steady, yet the share of newcomers answered by a GenAI reviewer rose from 0.9\% to 19.9\%, while the share answered by a human fell from 74.8\% to 64.3\%. In the focal period, human responses were associated with more subsequent PRs in the 12~weeks after the first PR was opened. When no human had responded, we found no such association for GenAI responses. GenAI reviewers provided technical support to a larger share of the newcomers they answered than humans did (69.8\%~vs.~58.5\%). Yet human technical support was associated with more subsequent PRs, whereas GenAI technical support was not. This contrast persisted in within-newcomer comparisons with the first PR’s state held fixed. Among newcomers who used coding agents to prepare their first PRs, human responses and human technical support were also associated with more subsequent contributions.

These findings reveal a responsiveness illusion. When GenAI responses are counted alongside human responses, a stable overall response rate can mask a decline in human reach, even as human responses remain associated with more subsequent contributions. Projects and platforms should therefore distinguish human from automated responses in their responsiveness metrics and review workflows and use this distinction to guide the allocation of limited maintainer attention. As platforms begin to let GenAI reviews count toward required approvals, keeping this distinction clear will become increasingly important for sustaining newcomer participation.

%% file: sections/10-data-availability.tex
\section*{Data Availability}
\pdfbookmark[1]{Data Availability}{10-data-availability}

The replication package at \ReplicationLink{} contains a dataset of newcomers’ first PRs, the responses they received, and their subsequent PRs, along with the codebook, annotation prompts, and a manually annotated validation sample. We provide lists of GenAI reviewer and traditional bot accounts and the code for classifying responders. We also provide a tool that reconstructs first PRs as they were at creation and detects traces of coding-agent use, along with the full rules for flagging possibly repeated PRs. The package includes the analysis code, the sample for each model, and full estimates for the main analyses and robustness checks.

%% file: sections/11-ethics.tex
\section*{Ethics}
\pdfbookmark[1]{Ethics}{11-ethics}

We used only publicly available GitHub data collected through GitHub’s APIs and did not contact any developers. For content coding, we sent public response text to OpenAI’s API. We report results in aggregate and do not name individual developers or community maintainers in the paper.

%% file: sections/appendices.tex
\section*{Appendix}

{\raggedright Appendices~\ref{app:a} and~\ref{app:b} detail the study measures, and Appendices~\ref{app:c} and~\ref{app:d} \mbox{supplement the RQ3 analyses}.\par}

\appendix
\counterwithin*{table}{section}
\counterwithin*{figure}{section}
\renewcommand{\thetable}{\Alph{section}\arabic{table}}
\renewcommand{\thefigure}{\Alph{section}\arabic{figure}}
\renewcommand{\theHtable}{appendix.\Alph{section}.\arabic{table}}
\renewcommand{\theHfigure}{appendix.\Alph{section}.\arabic{figure}}

\section{Responder Classification}\label{app:a}

Table~\ref{tab:responders} lists the classification rules and the number of responses assigned to each type, out of 1,032,371 in total.

\input{tables/tableA1}

\begin{figure}[!htbp]
  \centering
  \includegraphics[width=.91\linewidth,trim={8bp 10bp 28bp 4bp},clip]{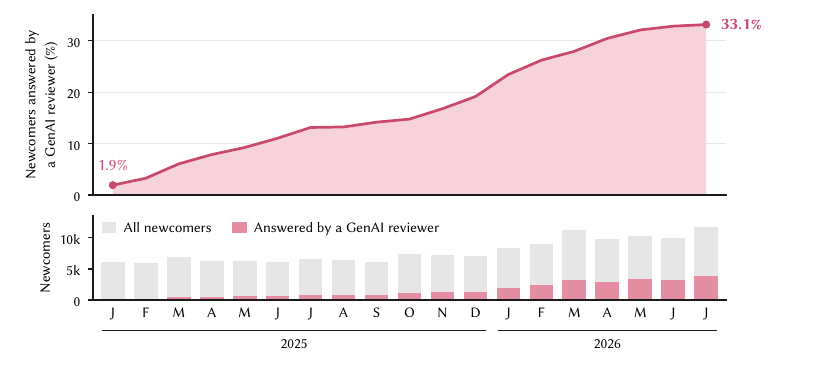}
  \caption{Monthly share of newcomers answered by a GenAI reviewer in the focal period. Newcomers are grouped by the month in which they opened their first PR. The line uses all newcomers in each month as the denominator. Gray bars show all newcomers and pink bars show those answered by a GenAI reviewer within the response window.}
  \Description{Monthly counts and shares from January 2025 to July 2026. The percentage of newcomers receiving a GenAI response rises from 1.9 to 33.1.}
  \label{fig:genai-reviewer-monthly}
\end{figure}

\textbf{github-actions[bot].} Workflows can run LLM-based review through this generic account. We scanned all 70,754 of its responses for the names of LLM vendors, AI review frameworks, and 16 AI review actions compiled in prior work~\citep{sun2026does}; 1,304 responses (1.8\%) matched. A manual check of the most frequent matching templates found many false positives, such as welcome messages that mention a project’s AI policy, build logs of AI projects, and a human reviewer whose name contains a matched stem. Because each repository runs its own workflows with its own templates, separating GenAI reviews from such matches with a limited set of text rules is difficult. These responses are also few: even if every match were counted, they would make up 0.13\% of all responses. We therefore classify the account as a traditional bot as a whole rather than splitting its responses~by~text.

\FloatBarrier
\section{Agent Trace Detection}\label{app:b}

Table~\ref{tab:traces} summarizes the detection rules. They cover 56 coding agents. A match to any rule marks a first PR as agent-assisted. The replication package contains the full rule set.

\begingroup
\input{tables/tableB1}

Figure~\ref{fig:agent-assisted-monthly} covers only first PRs opened by identifiable individuals. Its percentages are therefore not directly comparable with estimates from studies that also include PRs opened by agent accounts.

\begin{figure}[!htbp]
  \centering
  \includegraphics[width=.91\linewidth,trim={8bp 10bp 28bp 4bp},clip]{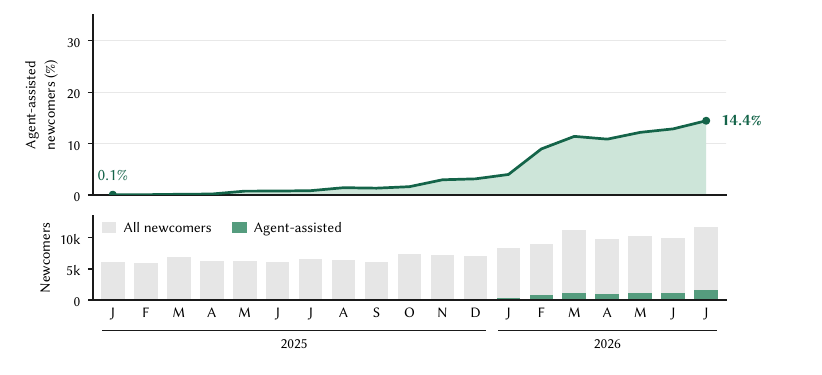}
  \caption{Monthly share of newcomers whose first PR showed agent traces at creation in the focal period. Newcomers are grouped by the month in which they opened their first PR. The line uses only newcomers whose agent status could be determined as the denominator. Gray bars show all newcomers and green bars show those with detected agent traces.}
  \Description{Monthly counts and shares from January 2025 to July 2026. The percentage of first PRs with agent traces among those with known status rises from 0.1 to 14.4.}
  \label{fig:agent-assisted-monthly}
\end{figure}

\FloatBarrier
\section{Types of Technical Support}\label{app:c}

Table~\ref{tab:technical} reports the models from Section~\ref{sec:6-3} with separate indicators for T1, T2, and T3 from each source. Consider GenAI support for the 48,641 newcomers in the within-newcomer analysis. The daily records show that only 89 had ever received T2 without yet receiving T1, and only 22 had ever received T3 without yet receiving T1 or T2. Because different types of technical support from the same source often co-occurred, we do not interpret the estimates separately.

\input{tables/tableC1}

\FloatBarrier
\endgroup
\section{Agent-assisted Newcomers}\label{app:d}

Tables~\ref{tab:agent-between} and~\ref{tab:agent-within} report the between-newcomer and within-newcomer estimates underlying Figure~\ref{fig:agent-assisted}, respectively. The ratio is the IRR for agent-assisted newcomers divided by that for other newcomers. The adjusted $p$-values test whether the two IRRs differ.

\input{tables/tableD1}

\input{tables/tableD2}

Table~\ref{tab:agent-within} omits two comparisons below the 100-newcomer threshold (Section~\ref{sec:6-1-4}). Among agent-assisted newcomers with at least one subsequent PR, the number whose exposure changed from 0 to 1 was 95 for technical support from traditional bots and 40 for social support from GenAI reviewers. We applied the BH correction separately to each model. Each responder-type model had three tests. With the three no-support indicators, the support-type models had 12 tests between newcomers and 10 within newcomers. Bold values in both tables indicate $p_{\mathrm{BH}} < 0.05$.

\FloatBarrier

%% file: tables/tableA1.tex
\begin{table}[!htbp]
\centering
\caption{Responder classification, in the order applied.}
\label{tab:responders}
\footnotesize
\setlength{\tabcolsep}{4pt}
\renewcommand{\arraystretch}{1.04}
\begin{tabularx}{\linewidth}{@{}L{.195\linewidth}Yr@{}}
\toprule
\textbf{Responder type} & \textbf{Classification rule} & \textbf{Responses (share)} \\
\midrule
GenAI reviewer & A match on our list of 56 GenAI reviewer accounts & 63,035 (6.1\%) \\
\addlinespace[3pt]
Traditional bot & GitHub bot type (including records without a login), a [bot] suffix, or a match on either the public list of 1,033 bot accounts~\citep{chidambaram2025bot} or our manually compiled list of 111 additional accounts & 326,104 (31.6\%) \\
\addlinespace[3pt]
Unknown & Ghost or deleted accounts and other unidentifiable accounts not classified as bots & 13,464 (1.3\%) \\
\addlinespace[3pt]
Human & All remaining accounts & 629,768 (61.0\%) \\
\bottomrule
\end{tabularx}
\end{table}

%% file: tables/tableB1.tex
\begin{table}[!htbp]
\centering
\caption{Rules for detecting coding-agent traces at the creation of a newcomer’s first PR.}
\label{tab:traces}
\small
\setlength{\tabcolsep}{5pt}
\renewcommand{\arraystretch}{1.00}
\begin{tabularx}{\linewidth}{@{}L{.195\linewidth}Yc@{}}
\toprule
\textbf{Trace type} & \textbf{Checked fields} & \textbf{No. of rules} \\
\midrule
Branch name & Agent-specific markers in the PR’s head branch name, such as \texttt{codex/} and \texttt{cursor/} & 13 \\
\addlinespace
Author identity & The PR author’s login and each commit author’s login, name, and email address & 89 \\
\addlinespace
Declarations of agent use & Statements or signatures in PR descriptions and commit messages, such as \texttt{Generated by Claude Code}, as well as structured signatures in commit messages & 158 \\
\bottomrule
\end{tabularx}
\end{table}

%% file: tables/tableC1.tex
\begin{table}[!htbp]
\centering
\caption{IRRs for subsequent PRs by source and type of technical support.}
\label{tab:technical}
\small
\setlength{\tabcolsep}{5pt}
\renewcommand{\arraystretch}{1.00}
\begin{tabularx}{\linewidth}{@{}Y>{\centering\arraybackslash}p{.3\linewidth}>{\centering\arraybackslash}p{.3\linewidth}@{}}
\toprule
\textbf{Source and type} & \textbf{Between newcomers} & \textbf{Within the same newcomer} \\
\midrule
Human T1 & 1.60 {\footnotesize\color{black!65}[1.46,~1.75]} & 1.94 {\footnotesize\color{black!65}[1.76,~2.14]} \\
GenAI T1 & 1.02 {\footnotesize\color{black!65}[0.89,~1.18]} & 1.42 {\footnotesize\color{black!65}[1.16,~1.74]} \\
Traditional bot T1 & 0.85 {\footnotesize\color{black!65}[0.60,~1.20]} & 1.14 {\footnotesize\color{black!65}[0.65,~1.98]} \\
\addlinespace[1.5pt]
\addlinespace
Human T2 & 1.04 {\footnotesize\color{black!65}[0.96,~1.12]} & 1.20 {\footnotesize\color{black!65}[1.10,~1.30]} \\
GenAI T2 & 1.09 {\footnotesize\color{black!65}[0.96,~1.24]} & 0.85 {\footnotesize\color{black!65}[0.71,~1.02]} \\
Traditional bot T2 & 1.35 {\footnotesize\color{black!65}[0.96,~1.91]} & 1.45 {\footnotesize\color{black!65}[0.78,~2.72]} \\
\addlinespace[1.5pt]
\addlinespace
Human T3 & 1.21 {\footnotesize\color{black!65}[1.11,~1.30]} & 1.32 {\footnotesize\color{black!65}[1.21,~1.43]} \\
GenAI T3 & 0.83 {\footnotesize\color{black!65}[0.74,~0.94]} & 0.88 {\footnotesize\color{black!65}[0.73,~1.06]} \\
Traditional bot T3 & 0.84 {\footnotesize\color{black!65}[0.59,~1.21]} & 1.00 {\footnotesize\color{black!65}[0.65,~1.53]} \\
\bottomrule
\end{tabularx}
\end{table}

%% file: tables/tableD1.tex
\begin{table}[!htbp]
\centering
\caption{Between-newcomer comparisons for agent-assisted and other newcomers.}
\label{tab:agent-between}
\small
\setlength{\tabcolsep}{2pt}
\renewcommand{\arraystretch}{1.04}
\begin{tabular*}{\linewidth}{@{\extracolsep{\fill}}lcccr@{}}
\toprule
\makebox[\widthof{\enspace Traditional bot technical support}][l]{\textbf{Response or support}} & \begin{tabular}[b]{@{}c@{}}\textbf{Other newcomers}\\\textbf{IRR [95\% CI]}\end{tabular} & \begin{tabular}[b]{@{}c@{}}\textbf{Agent-assisted}\\\textbf{IRR [95\% CI]}\end{tabular} & \begin{tabular}[b]{@{}c@{}}\textbf{Ratio}\\[0pt]\textbf{[95\% CI]}\end{tabular} & {\boldmath $p_{\mathrm{BH}}$} \\
\midrule
\multicolumn{5}{@{}l}{\textit{Responder types}} \\
\enspace Human only & 1.78 {\footnotesize\color{black!65}[1.60,~1.97]} & 1.83 {\footnotesize\color{black!65}[1.34,~2.52]} & 1.03 {\footnotesize\color{black!65}[0.76,~1.41]} & 0.84 \\
\enspace GenAI only & 0.86 {\footnotesize\color{black!65}[0.71,~1.05]} & 0.70 {\footnotesize\color{black!65}[0.45,~1.07]} & 0.81 {\footnotesize\color{black!65}[0.58,~1.13]} & 0.37 \\
\enspace Traditional bot response & 1.15 {\footnotesize\color{black!65}[0.99,~1.33]} & 0.98 {\footnotesize\color{black!65}[0.73,~1.30]} & 0.85 {\footnotesize\color{black!65}[0.65,~1.12]} & 0.37 \\
\addlinespace[3pt]
\multicolumn{5}{@{}l}{\textit{Support types}} \\
\enspace Human technical support & 1.74 {\footnotesize\color{black!65}[1.59,~1.90]} & 1.85 {\footnotesize\color{black!65}[1.17,~2.93]} & 1.06 {\footnotesize\color{black!65}[0.67,~1.70]} & 0.83 \\
\enspace GenAI technical support & 1.08 {\footnotesize\color{black!65}[0.99,~1.19]} & 0.85 {\footnotesize\color{black!65}[0.62,~1.17]} & 0.79 {\footnotesize\color{black!65}[0.57,~1.09]} & 0.29 \\
\enspace Traditional bot technical support & 0.84 {\footnotesize\color{black!65}[0.65,~1.08]} & 1.43 {\footnotesize\color{black!65}[0.90,~2.27]} & 1.71 {\footnotesize\color{black!65}[1.09,~2.69]} & 0.11 \\
\addlinespace
\enspace Human process support & 1.03 {\footnotesize\color{black!65}[0.93,~1.13]} & 0.98 {\footnotesize\color{black!65}[0.64,~1.50]} & 0.95 {\footnotesize\color{black!65}[0.61,~1.48]} & 0.83 \\
\enspace GenAI process support & 0.98 {\footnotesize\color{black!65}[0.77,~1.24]} & 1.86 {\footnotesize\color{black!65}[0.98,~3.53]} & 1.90 {\footnotesize\color{black!65}[0.92,~3.91]} & 0.20 \\
\enspace Traditional bot process support & 1.00 {\footnotesize\color{black!65}[0.86,~1.18]} & 0.63 {\footnotesize\color{black!65}[0.49,~0.81]} & 0.63 {\footnotesize\color{black!65}[0.49,~0.81]} & \textbf{0.003} \\
\addlinespace
\enspace Human social support & 1.18 {\footnotesize\color{black!65}[1.09,~1.27]} & 0.80 {\footnotesize\color{black!65}[0.58,~1.12]} & 0.68 {\footnotesize\color{black!65}[0.48,~0.97]} & 0.11 \\
\enspace GenAI social support & 1.14 {\footnotesize\color{black!65}[0.88,~1.48]} & 0.64 {\footnotesize\color{black!65}[0.38,~1.08]} & 0.56 {\footnotesize\color{black!65}[0.32,~0.96]} & 0.11 \\
\enspace Traditional bot social support & 0.76 {\footnotesize\color{black!65}[0.63,~0.91]} & 0.94 {\footnotesize\color{black!65}[0.64,~1.39]} & 1.24 {\footnotesize\color{black!65}[0.89,~1.74]} & 0.34 \\
\bottomrule
\end{tabular*}
\end{table}

%% file: tables/tableD2.tex
\begin{table}[!htbp]
\centering
\caption{Within-newcomer comparisons for agent-assisted and other newcomers.}
\label{tab:agent-within}
\small
\setlength{\tabcolsep}{2pt}
\renewcommand{\arraystretch}{1.04}
\begin{tabular*}{\linewidth}{@{\extracolsep{\fill}}lcccr@{}}
\toprule
\makebox[\widthof{\enspace Traditional bot technical support}][l]{\textbf{Response or support}} & \begin{tabular}[b]{@{}c@{}}\textbf{Other newcomers}\\\textbf{IRR [95\% CI]}\end{tabular} & \begin{tabular}[b]{@{}c@{}}\textbf{Agent-assisted}\\\textbf{IRR [95\% CI]}\end{tabular} & \begin{tabular}[b]{@{}c@{}}\textbf{Ratio}\\[0pt]\textbf{[95\% CI]}\end{tabular} & {\boldmath $p_{\mathrm{BH}}$} \\
\midrule
\multicolumn{5}{@{}l}{\textit{Responder types}} \\
\enspace Human only & 2.89 {\footnotesize\color{black!65}[2.55,~3.28]} & 2.02 {\footnotesize\color{black!65}[1.49,~2.75]} & 0.70 {\footnotesize\color{black!65}[0.52,~0.94]} & 0.060 \\
\enspace GenAI only & 1.06 {\footnotesize\color{black!65}[0.89,~1.26]} & 0.97 {\footnotesize\color{black!65}[0.67,~1.40]} & 0.92 {\footnotesize\color{black!65}[0.65,~1.30]} & 0.62 \\
\enspace Traditional bot response & 1.08 {\footnotesize\color{black!65}[0.94,~1.24]} & 0.95 {\footnotesize\color{black!65}[0.74,~1.21]} & 0.87 {\footnotesize\color{black!65}[0.67,~1.14]} & 0.48 \\
\addlinespace[3pt]
\multicolumn{5}{@{}l}{\textit{Support types}} \\
\enspace Human technical support & 2.35 {\footnotesize\color{black!65}[2.13,~2.60]} & 1.93 {\footnotesize\color{black!65}[1.29,~2.89]} & 0.82 {\footnotesize\color{black!65}[0.54,~1.24]} & 0.43 \\
\enspace GenAI technical support & 1.21 {\footnotesize\color{black!65}[1.03,~1.41]} & 0.95 {\footnotesize\color{black!65}[0.65,~1.40]} & 0.79 {\footnotesize\color{black!65}[0.53,~1.17]} & 0.40 \\
\enspace Human process support & 1.22 {\footnotesize\color{black!65}[1.09,~1.36]} & 0.97 {\footnotesize\color{black!65}[0.71,~1.32]} & 0.79 {\footnotesize\color{black!65}[0.58,~1.09]} & 0.32 \\
\enspace GenAI process support & 0.96 {\footnotesize\color{black!65}[0.73,~1.27]} & 2.22 {\footnotesize\color{black!65}[0.91,~5.42]} & 2.31 {\footnotesize\color{black!65}[0.89,~6.00]} & 0.21 \\
\enspace Traditional bot process support & 1.02 {\footnotesize\color{black!65}[0.86,~1.21]} & 0.60 {\footnotesize\color{black!65}[0.46,~0.79]} & 0.59 {\footnotesize\color{black!65}[0.45,~0.78]} & \textbf{0.002} \\
\enspace Human social support & 1.74 {\footnotesize\color{black!65}[1.60,~1.90]} & 1.11 {\footnotesize\color{black!65}[0.79,~1.57]} & 0.64 {\footnotesize\color{black!65}[0.45,~0.90]} & 0.058 \\
\enspace Traditional bot social support & 0.73 {\footnotesize\color{black!65}[0.57,~0.95]} & 1.04 {\footnotesize\color{black!65}[0.72,~1.48]} & 1.41 {\footnotesize\color{black!65}[0.96,~2.09]} & 0.21 \\
\bottomrule
\end{tabular*}
\end{table}